%% file: main.tex
\documentclass[10pt,twocolumn,superscriptaddress,prl,showpacs,floatfix,aps]{revtex4-2}
\usepackage[utf8]{inputenc}
\usepackage{amsmath}
\usepackage{amssymb}
\usepackage{graphicx}
\usepackage{svg}
\usepackage{xspace}
\usepackage{mathtools}
\usepackage{amsfonts}
\usepackage{bm}
\usepackage{bbm}
\usepackage{dsfont}
\usepackage{soul}
\usepackage{comment}
\usepackage{physics}
\usepackage[normalem]{ulem}
\usepackage{babel}
\usepackage{xcolor}
\usepackage[final]{hyperref} 
\hypersetup{
	colorlinks=true, 
	linkcolor=blue, 
	citecolor=blue, 
	filecolor=magenta, 
	urlcolor=blue 
}
\usepackage[american,siunitx]{circuitikz}
\usepackage{amsmath}
\usetikzlibrary{shapes,decorations.pathmorphing}
\usetikzlibrary{decorations.pathreplacing}

\newcommand{\id}{\mathbbm{1}}
\newcommand{\ba}{\begin{array}}
\newcommand{\ea}{\end{array}}
\newcommand{\be}{\begin{equation}}
\newcommand{\ee}{\end{equation}}
\newcommand{\bea}{\begin{eqnarray}}
\newcommand{\eea}{\end{eqnarray}}
\newcommand{\SEE}{S_{\rm EE}}
\newcommand{\Sbar}{\overline{S}_{\rm EE}}
\newcommand{\wcrit}{w^\ast}
\newcommand{\DeltS}{\Delta S}

\begin{document}

\title{Competing active steering objectives can drive entanglement transitions}

\author{Samuel Morales}
 \affiliation{J\"ulich Supercomputing Centre, Forschungszentrum J\"ulich, 52425 J\"ulich, Germany}

\author{Reinhold Egger}
\affiliation{Institut f\"ur Theoretische Physik, Heinrich-Heine-Universit\"at, 40225 D\"usseldorf, Germany}

\author{Yuval Gefen}
\affiliation{Department of Condensed Matter Physics, Weizmann Institute, 7610001 Rehovot, Israel}

\author{Igor Gornyi}
\affiliation{\mbox{Institute for Quantum Materials and Technologies, Karlsruhe Institute of Technology, 76021 Karlsruhe, Germany} }
\affiliation{\mbox{Institut f\"ur Theorie der Kondensierten Materie, Karlsruhe Institute of Technology, 76128 Karlsruhe, Germany}}

\begin{abstract} 
We show that competing objectives in active steering protocols can drive an entanglement transition in ensembles of measurement-conditioned state trajectories.
Varying the relative target weight at otherwise fixed resources produces a sharp change in the distribution of trajectory entanglement.
The transition occurs already for two qubits and over finite observation times.
It is not of a critical scaling type and distinct from entanglement transitions 
in monitored many-body systems. 
We develop a weak-measurement theory that traces the transition to abrupt switches in optimal feedback.
\end{abstract}

\maketitle

\emph{Introduction.---}Quantum measurements provide powerful means to not only extract information about quantum states but also to influence them by exploiting measurement backaction \cite{Wiseman2010,Zhang2017}. Different protocols for ``steering'' quantum states toward a designated target state $|\Psi_f\rangle$ by such mechanisms have been proposed. Here, steering is used as proxy for guiding the state by a cycle of weak measurements, distinct from the concept of quantum steering in quantum information \cite{Uola2020}. Broadly speaking, one can distinguish passive steering \cite{Roy2020,Kumar2020,Kumar2022,Google2023,Medina2024,WangGefen2025}, where measurement outcomes are discarded and do not directly influence subsequent steps, and active steering \cite{Sivak2022,Liu2022a,Friedman2023,Herasymenko2023,Ravindranath2023,Morales2024,Hauser2024,Ackermann2025,Morales2025}, where controller feedback operations conditioned on the history of measurement outcomes determine the following steps. Such protocols facilitate access to arbitrary target states \cite{Ticozzi2012,Morales2024}, convergence is typically faster \cite{Herasymenko2023,Morales2025}, and errors may be corrected \cite{Ackermann2025}. 
On the experimental side, monitored protocols with active feedback have been realized, e.g., in Refs.~\cite{Liu2016,Minev2019,Volya2024,Wu2026}, where the objectives used by the controller become part of the dynamics. 

A controller may have to pursue several goals that cannot be met
simultaneously. In open-loop control, such trade-offs have been
studied, e.g., in terms of Pareto fronts~\cite{Chakrabarti2008,Sun2017}. In measurement-based feedback, changing the relative weight of two goals can alter a reset strategy~\cite{Reuer2023} or switch the measured
observable~\cite{Erdman2025}. The choice of the feedback objective may 
determine the optimal strategy~\cite{Wiseman2008,Martin2017} and can
even decide whether the unconditional steady state is entangled~\cite{Winkler2025}. 
Whether the balance between goals can serve as a control parameter for
an entanglement transition in the conditioned trajectory ensemble has remained open.

Here, we show that it can. We consider two distinct, not necessarily orthogonal target states and account for fixed quantum resources: the detector architecture, measurement strength, and set of available feedback operations are not changed. Varying only the relative weight of two target costs switches the state-dependent feedback policy and produces a sharp reorganization of the conditioned trajectory ensemble. 
For targets with different entanglement, this reorganization can produce a sharp change in the ensemble-averaged entanglement. It occurs already for two qubits and is demonstrated for up to five qubits below.
Using an ideal two-qubit click model (weak-measurement theory), where only detector clicks can change the state, we show that the mean entropy jumps at finite time. 
At finite measurement strength, the observed rise of the excess entropy is approximately described by a power law over a finite interval. 

We rely on the active steering protocol of Ref.~\cite{Morales2024}
to simultaneously steer the state trajectory $|\Psi(t)\rangle$ toward two different pure target states $|\Psi_f^{(1)}\rangle$ and $|\Psi_f^{(2)}\rangle$ with respective weights $1-w$ and $w$, where $0\le w\le 1$. We assume that $|\Psi_f^{(1)}\rangle$
($|\Psi_f^{(2)}\rangle$) corresponds to a highly (weakly) entangled state. 
With measurement resources otherwise held fixed, the control parameter $w$ affects the cost function
\begin{equation}\label{costfct1}
{\cal C}_w(t) = (1-w) C_1(t) + w C_2(t) 
\end{equation}
determining the feedback mechanism. Here, $C_j(t)\ge 0$ is a cost function for steering toward $|\Psi_f^{(j)}\rangle$, where $C_j=0$ if and only if 
$|\Psi\rangle=e^{i\zeta}|\Psi_f^{(j)}\rangle$ with arbitrary phase $\zeta$. 
Starting from a pure initial state, the physically relevant object is the ensemble of conditional pure-state trajectories generated by repeated measurement, feedback, and state-dependent decision-making. The cost function determines which operation will be performed next, the measurement outcome changes the state stochastically, and the following decision is made from that new state. 
The full trajectory measure can change if the balance of the competing steering objectives (parametrized by $w$) is modified. 
 
Our numerical analysis and weak-measurement theory reveal sharp transitions in the entanglement of the conditioned trajectory ensemble driven by this competition, where the initial state provides a second control parameter. We assume a one-parameter class of initial states $|\Psi(t=0;a)\rangle$, where the real parameter $a$ determines the starting point from which the sequence of state-dependent decisions and stochastic measurement outcomes follows. 
At fixed $a$, we locate the steepest drop in the mean terminal entanglement entropy $\Sbar(w,a)$ from the peak of the numerically estimated $|\partial_w\Sbar|$; we call the resulting curve $\wcrit(a)$ the ridge. Over a finite interval below the ridge, simulation results are well described by 
\begin{align}\label{criticalEE}
\begin{split}
\Sbar(w,a)&=S_{\rm low}(a)+\DeltS(w,a),\\
\DeltS(w,a)&\simeq B(a)\left[\wcrit(a)-w\right]^{\alpha(a)},
\end{split}
\end{align}
where $S_{\rm low}(a)$ is the large-$w$ baseline, $\Delta S$ the excess entropy, $B(a)>0$, and $\alpha(a)$ an effective exponent.  
Above the ridge, $\Sbar$ is close to $S_{\rm low}(a)$, but a small tail in $\Delta S$ 
persists. 
Up to a larger weight $w_c(a)$, some sequences of
outcomes still reach maximal entanglement, with little effect on the
mean. For larger $w$, none does; this defines the transition to a
low-entanglement phase, in which partial entanglement can survive. In
the ideal click model, $\Sbar(w)$ drops in sharp steps at switches of
the optimal feedback choices, which yields analytical predictions for
$w_c(a)$ and $\wcrit(a)$.
At finite pulse strength, Eq.~\eqref{criticalEE} then empirically describes the envelope of many small steps. 

This entanglement transition occurs in finite systems---even for two qubits---and over a finite observation time,
suggesting direct experimental tests in few-qubit settings
\cite{Minev2019,Cujia2019,Kim2021a,Koh2023,Volya2024,Wu2026,Cai2024}.
It requires no thermodynamic limit, and we do not interpret $\alpha$ as a critical exponent \cite{Cardy1996}. 
It also differs from entanglement transitions in monitored many-body systems \cite{Fisher2023} and in adaptive circuits
\cite{Friedman2023,Ravindranath2023,Iadecola2023,ODea2024},
which are tuned by the rate or strength of measurements and/or feedback relative to unitary evolution.
Here, we keep the apparatus and the available couplings fixed and vary the controller's priorities. Related work on quantum control landscapes \cite{Beato2025a,Beato2025b} 
varies the resources available for reaching a fixed target state. 
The weak-measurement theory below shows in detail how competing target costs change the sequence
of feedback operations, resulting in a sharp reorganization of the trajectory ensemble with an
associated entanglement transition.  This mechanism could then be used in practice for ``entanglement steering'' protocols.

\begin{figure}[t]
\centering
\resizebox{\columnwidth}{!}{\input{f1}}
\caption{
Two-qubit active steering: A Bell measurement of the detectors ($d_n$, blue circles) can entangle the system qubits ($s_n$, orange squares). The controller chooses the couplings $K_n$ (dashed lines) for the next cycle of duration $\delta t$ by minimizing the predicted change in the cost function ${\cal C}_w$ using the predictor of Ref.~\cite{Morales2024}, see Eq.~\eqref{eq:implemented}.}
\label{fig1}
\end{figure}
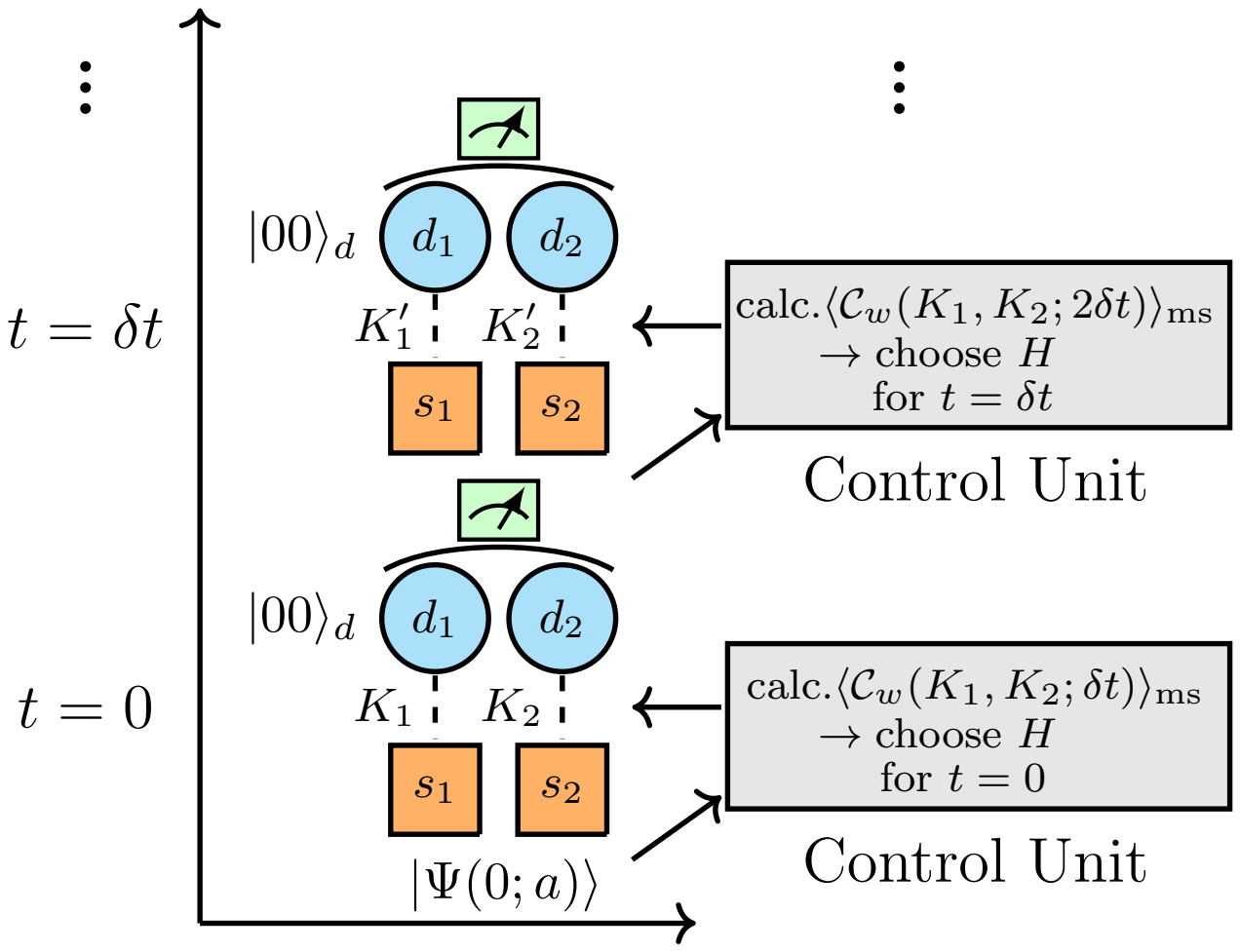

\emph{Active steering protocol.---}We implement active steering protocols with two competing objectives. 
Here, we describe the case of $N=2$ system qubits without
direct couplings, see Fig.~\ref{fig1}; the generalization to $N>2$ qubits follows accordingly from Ref.~\cite{Morales2024}. 
Weak measurements are implemented by weakly coupling each
system qubit to its own detector qubit and projectively
measuring the detector qubits in each measurement cycle,
with the detector qubits always re-initialized in the state
$|00\rangle_d$. 
One then turns on a coupling Hamiltonian $H_{K_1}+H_{K_2}$,
where the steering operators $H_{K_n}$ for the $n$-th 
system-detector pair can be chosen from a fixed small 
Pauli operator set labeled by $K_{n}$,
\begin{equation}\label{steeringop}
H_{K_n}= J \sigma_n^{\gamma_n}\tau_n^{\beta_n}, \quad K_n=(\gamma_n,\beta_n).
\end{equation}
Here, the Pauli operators $\sigma_n^{\gamma_n}$ ($\tau_n^{\beta_n}$) act on the respective system 
(detector) qubit with $\gamma_n\in \{x,y,z\}$ and $\beta_n\in \{x,y\}$; 
the coupling strength $J$ is assumed constant.
After the cycle time $\delta t$, 
the Hamiltonian is switched off, and the detector qubits 
are projectively measured in their Bell pair basis $\{|\Phi_{\xi,\eta}\rangle_d\}$. For even ($\xi=0$) and odd ($\xi=1$) parity and symmetry index $\eta=\pm 1$, we have
\begin{align} \label{bell}
\begin{split}
 |\Phi_{0,\pm 1}\rangle_d&= (|00\rangle_d\pm |11\rangle_d)/\sqrt2,\\ 
|\Phi_{1,\pm 1}\rangle_d&= (|01\rangle_d\pm |10\rangle_d)/\sqrt2. 
\end{split}
\end{align}
The detector Bell measurement can entangle the two system qubits by entanglement swapping \cite{Morales2024}. For the chosen couplings $K=(K_1,K_2)$, we define Kraus operators
$M_{\xi,\eta}^{K}={}_d\langle\Phi_{\xi,\eta}|e^{-i\delta t(H_{K_1}+H_{K_2})}|00\rangle_d$.
The conditional state update is \cite{Wiseman2010,Zhang2017}
\begin{equation}\label{update}
 \ket{\Psi(t+\delta t)}=
 \frac{M_{\xi,\eta}^{K}\ket{\Psi(t)}}{\|M_{\xi,\eta}^{K}\ket{\Psi(t)}\|},
\end{equation}
where the outcome $(\xi,\eta)$ has probability $\|M_{\xi,\eta}^{K}\ket{\Psi(t)}\|^2$.
We use this finite-pulse update in the simulations. The End Matter gives the explicit two-qubit operators and their weak-measurement limit.

We employ a cost-function-based decision-making policy, where ${\cal C}_w(t)$ in Eq.~\eqref{costfct1} depends on the single-target cost functions
\begin{align}\label{costfct2}
\begin{split}
 C_j(t) &= p\left(1-\left|\langle\Psi(t)|\Psi_f^{(j)}\rangle\right|^2\right)\\
 &+ \frac{1-p}{4}
 \sum_{n=1,2} {\rm Tr}_n \left( \rho_n(t)- \rho_{n,f}^{(j)} \right)^2,
 \end{split}
 \end{align}
with $0<p<1$; we use $p=0.1$ in the simulations.
In Eq.~\eqref{costfct2}, $\rho_1(t) ={\rm Tr}_2 |\Psi(t)\rangle\langle \Psi(t)|$ is the reduced density matrix (RDM) of the first system qubit and ``${\rm Tr}_n$'' is a trace over the Hilbert space of the $n$th qubit. Similarly, we define $\rho_2(t)$ and the RDMs $\rho_{n,f}^{(j)}$ for the target states. 
The terms $\propto p$ and $\propto (1-p)$ in Eq.~\eqref{costfct2} are the global infidelity and the squared distances between single-qubit RDMs, respectively. 
The global term rewards the overlap with a target state. For the Bell
target, the local terms reward entanglement, regardless of the
overlap: its reduced states are maximally mixed, $\rho_{n,f}^{(1)}=\mathbbm{1}/2$. Expanding the squares reduces the
local part of ${\cal C}_w$ to the purities ${\rm Tr}_n\rho_n^2$, with
weight $(1-p)/4$, and the overlaps ${\rm Tr}_n(\rho_n\rho_{n,f}^{(2)})$, with weight
${-(1-p)w/2}$. Entanglement of the conditioned state shows up as mixedness of its RDMs: ${\rm Tr}_n\rho_n^2$ equals $1$ for a product state and $1/2$ for every maximally entangled state. All maximally entangled states thus have identical local cost, even those orthogonal to the Bell target.
For pure states, Eqs.~\eqref{costfct1} and \eqref{costfct2} can effectively be written as a sum of squared distances from the full state and the reduced states of 
\begin{equation}\label{mixedw}
 \rho_w = (1-w) |\Psi_f^{(1)}\rangle\langle \Psi_f^{(1)}| + w |\Psi_f^{(2)}\rangle\langle \Psi_f^{(2)}|, 
\end{equation}
which serves as reference state for ${\cal C}_w$. For $0<w<1$, $\rho_w$ is mixed, whereas each conditioned trajectory remains pure. The cost cannot vanish, and therefore the controller has to compromise.

Following Ref.~\cite{Morales2024}, we minimize the predicted cost after the next cycle over the couplings $K$, 
see Eq.~\eqref{eq:implemented}. The guiding principle of this predictor is to resolve prospective outcomes that can reveal information about the system state. We call an odd-parity detector outcome $({\xi=1})$ a click. 
For equal detector axes, a click measures $\sigma_1^{\gamma_1}\sigma_2^{\gamma_2}$, where the predictor averages the costs of the two outcomes $\eta=\pm$ with their Born probabilities. 
For different detector axes, one instead obtains two equally likely unitary kicks which reveal no state information. The predictor \eqref{eq:implemented} then evaluates the cost of the average state; the order matters because the local cost in Eq.~\eqref{costfct2} is quadratic. This selective averaging acts like a ``dephasing lens'' on the predictor,
but every realized detector outcome is fully resolved in Eq.~\eqref{update}. We compare this
predictor with other predictors in the Supplemental Material (SM) \cite{SM}.
After each completed cycle, we test the target overlaps $F_j(t)=|\langle\Psi_f^{(j)}|\Psi(t)\rangle|$. With a predesignated fidelity threshold $F^\ast$, a trajectory is stopped and retained when either $F_j(t)>F^\ast$. For the simulation results, the trajectory is otherwise followed up to a cutoff of 500 cycles, where the final state is retained. For each parameter set, we collect 5000 trajectories.

\begin{figure} 
\centering
\includegraphics[width=\linewidth]{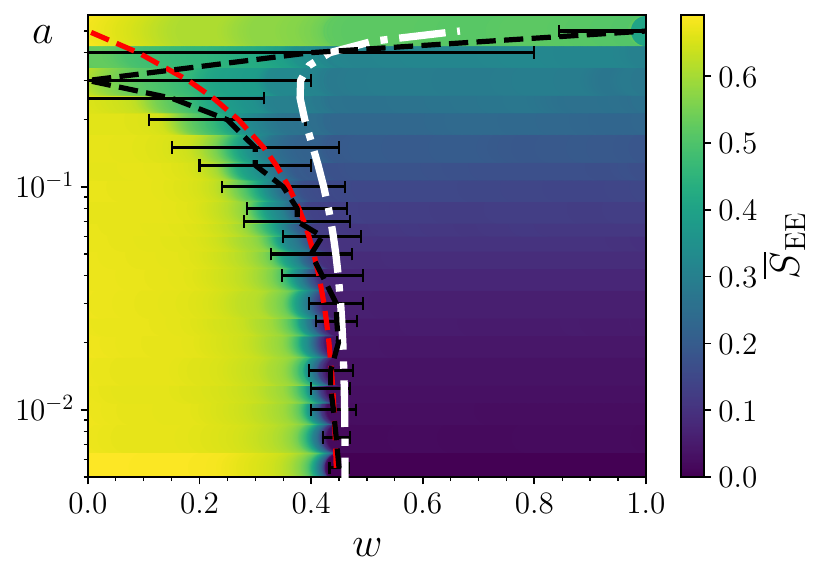}
\caption{
Averaged entanglement entropy $\Sbar(w,a)$ for the two-qubit states in Eqs.~\eqref{initstate} and \eqref{targets}, using a logarithmic $a$-axis with $J=1$, $\delta t=0.2$, and $F^\ast=0.99$. 
The black dashed curve marks numerical results for $\wcrit(a)$, where bars show the full ridge width \cite{SM}. Red and white curves show $w_0(a)$ [Eq.~\eqref{eqw0}] and $w_E(a)$ [Eq.~\eqref {eqwE}], 
respectively, which follow from our weak-measurement theory. 
}
\label{fig2}
\end{figure}
\begin{figure} 
\centering
\includegraphics[width=\linewidth]{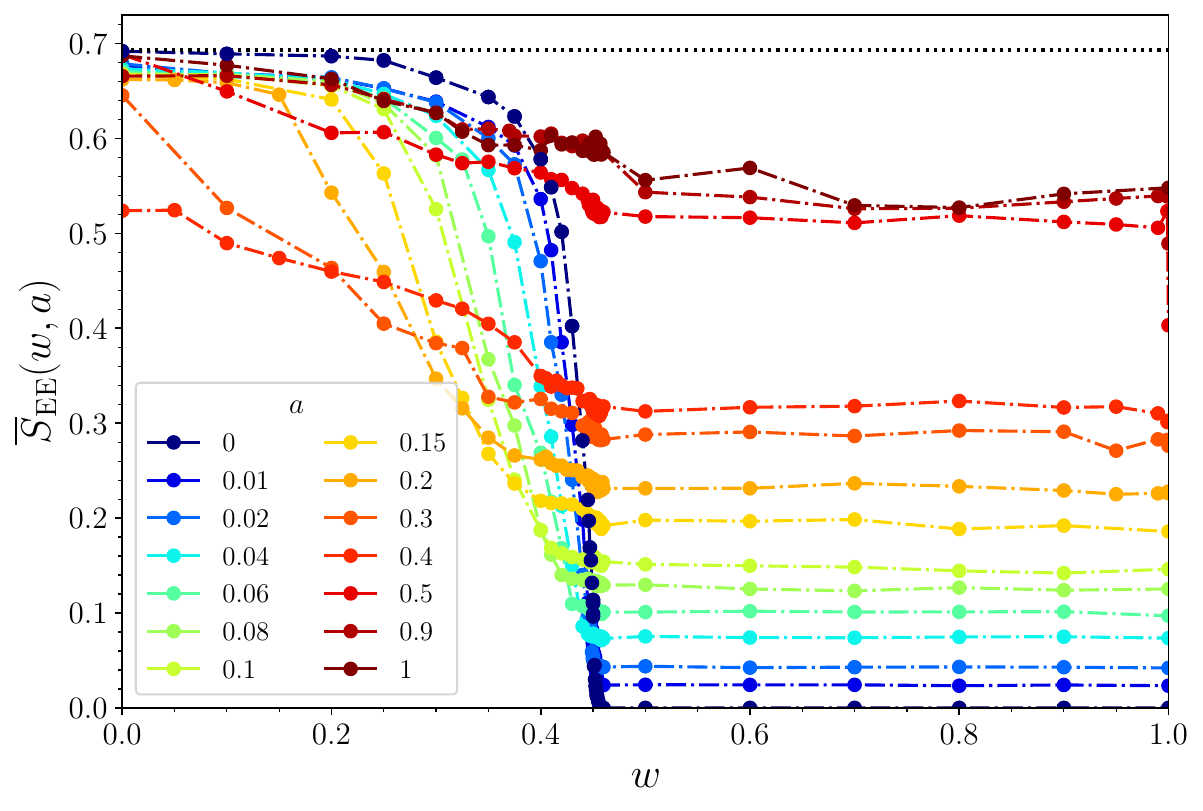}
\caption{ 
Mean entropy $\Sbar(w,a)$ vs $w$ at fixed $a$ for the parameters of Fig.~\ref{fig2}. The dotted line marks $\ln 2$. Dash-dotted curves are guides to the eye only. 
}
\label{fig3}
\end{figure}

\emph{Entanglement transition for two qubits.---}We now 
show results demonstrating the entanglement transition for
$N=2$, using the initial product states 
\begin{equation}\label{initstate}
|\Psi(0;a)\rangle= \sqrt{a}\,|00\rangle+\sqrt{1-a}\,|10\rangle ,\quad 0\le a\le 1,
\end{equation}
and the competing target states 
\begin{equation}\label{targets}
 |\Psi_f^{(1)}\rangle= |\Phi_{1,+}\rangle,\quad |\Psi_f^{(2)}\rangle=|11\rangle,
\end{equation}
with the Bell state $|\Phi_{1,+}\rangle$ as in
Eq.~\eqref{bell}. Other $N=2$ examples exhibiting the
entanglement transition, including also non-orthogonal
target states, are shown in the SM \cite{SM}. 
The mean entropy $\Sbar(w,a)$, 
where $S_{\rm EE}(t)=-{\rm Tr}_1[\rho_1(t)\ln\rho_1(t)]$, 
is shown in Fig.~\ref{fig2} as a color-scale plot in the $(w,a)$ plane. 
For small $a$, $\Sbar(w)$ levels off beyond the sharp drop at $\wcrit(a)$, 
see Fig.~\ref{fig3} for corresponding constant-$a$ cuts. 
Both the cycle cutoff and the finite fidelity tolerance can leave residual entropy $S_{\rm low}>0$ above the ridge \cite{SM}. 
For $a>0$, the conserved populations of qubit~1 retain part of this entropy even at long times.
For $a\agt 0.3$, the sharp entropy drop seen at small $a$ becomes difficult to resolve. 
We note that when $F^\ast$ is varied within $0.8\le F^\ast \le 0.99$
at $a=0$, the ridge remains near $\wcrit\approx 0.45$. 
Predictions of the ideal click model for $\wcrit(a)$ and $w_c(a)$ are also shown in Fig.~\ref{fig2}.
At small $a$, observing the residual tail in $\Delta S$ and the transition at $w_c(a)$
requires zooming into the curves in Fig.~\ref{fig3} \cite{SM}.
The numerical ridge in Fig.~\ref{fig2} is well approximated by $w_0(a)$ [Eq.~\eqref{eqw0}], 
where the preferred operation for the second click changes. 
Maximal entanglement remains accessible up to $w_c(a)\approx w_E(a)$ [Eq.~\eqref{eqwE}].

\emph{Weak-measurement theory for two qubits.---}We next discuss a theoretical framework that exposes the mechanism driving entanglement transitions for two qubits, see End Matter and SM \cite{SM} for details.
In the ideal click model, only clicks change the state.
The competing objectives determine which operation is preferred at each state, and we choose uniformly among operations tied for the lowest score. Taking, e.g., the initial state $\ket{10}$ with $a=0$ in Eq.~\eqref{initstate} and the Bell and product targets in Eq.~\eqref{targets}, the resulting click processes close on a finite set of product and maximally entangled states \cite{Dahlsten2006}. 
An entangling first click from $\ket{10}$
produces an even-parity maximally entangled state orthogonal to the Bell target, 
increasing the weighted global cost for $w<1/2$. Thus, only the local terms in Eq.~\eqref{costfct2} reward this step.
The weight $p$ controls this competition: the first click entangles only if $p<1/3$. 
For $p=0.1$ and $F^*=0.99$, maximal entanglement first appears on click one for $w<w_1=7/16$ and on click two for $w_1<w<w_2=9/20$. Above $w_2$, qubit 1 stays in $\ket{1}$ 
and all trajectories remain separable. We then find
\begin{equation}\label{weakmeastheory}
 \lim_{t\to\infty}\Sbar^{\rm click}(t;w)= \begin{cases}\ln2,&0\le w<9/20,\\
 0,&9/20<w\le 1. \end{cases}
\end{equation}
In fact, the jump at $w_2$ is already present at every positive time, where the ideal threshold $w_2=9/20$ agrees with the numerical ridge $\wcrit(0)\approx 0.45$ observed in Fig.~\ref{fig3}.

We now consider $0<a<1/2$, where
qubit~1 starts with populations $a$ and $1-a$. As long as the
controller keeps the $z$ axis on qubit~1, these populations are conserved and 
$\SEE\le h(a)$ with the binary entropy $h(a)$, see Eq.~\eqref{eq:hbound}.
Maximal entanglement thus requires a transverse axis on qubit~1. At a given
state, the score of each operation is linear in $w$.
As $w$ increases, the transverse axis on qubit~1 loses
against the $z$ axis at crossings that differ between the states reached by the
first clicks. 
For $w>w_1(a)$ [Eq.~\eqref{eq:preparation}], the first click has four equally likely outcomes.
Three lose their two-click route to maximal entanglement at
\begin{equation}
 w_0(a)=\frac{(1-p)(1-2a)}{2}.
 \label{eqw0}
\end{equation}
The fourth retains this route up to a weight $w_X(a)$ [Eq.~\eqref{eqwX}].  
Hence, $w_0(a)$ marks a steep drop in mean entropy, consistent with $\wcrit(a)\approx w_0(a)$, see Fig.~\ref{fig2}.
Later clicks can still produce maximal entanglement. For $a\ge a_F=1-(F^*)^2$ (which gives $a_F\approx 0.02$ for $F^\ast=0.99$) and $w_X(a)<1/2$, the last route closes at
\begin{equation}\label{eqwE}
 w_E(a) = \frac{(1-p)(1-2a)^2+4p\sqrt{a(1-a)}+2p}
 {2\left[1-2a+2p\sqrt{a(1-a)}+2p\right]},
\end{equation}
above which the bound $h(a)$ holds for every trajectory and, in fact, at any pulse
strength. For $w_X<w<w_E$, three kicks can prepare the even-parity state $\sqrt a\ket{00}+\sqrt{1-a}\ket{11}$, and a fourth click can produce the Bell target. For $a<a_F$, the product test $F_2>F^\ast$ already accepts the intermediate even-parity state, and thus $w_c(a)=w_X(a)$ in the ideal click model.   
Four consecutive clicks follow this route at any pulse strength, so that
$w_c(a)=w_E(a)$ for $a\ge a_F$. Between clicks, however, no-click
outcomes turn the state slightly and lift ties, so that small score
splittings rather than chance decide the next operation. This changes
the probabilities of the routes. In the ideal click model at long times,
the largest drop lies at $w_E(a)$ for $a_F\le a\alt0.14$ \cite{SM},
whereas the ridge at finite pulse strength follows $w_0(a)$.

The sharpness of the transition has a general origin.
With simultaneous objectives, feedback decisions change only at score crossings. Between crossings, decisions and hence trajectory probabilities do not change. For a finite cycle cutoff, the exact ensemble mean is thus a sequence of steps in $w$. 
If instead a single target is chosen independently in each cycle, with probabilities $1-w$ and $w$,
$\Sbar$ is a polynomial in $w$, and the transition becomes a smooth crossover~\cite{SM}. 
Feedback competition thus drives the entanglement transition.

\begin{figure}[t]
\centering
\includegraphics[width=\linewidth]{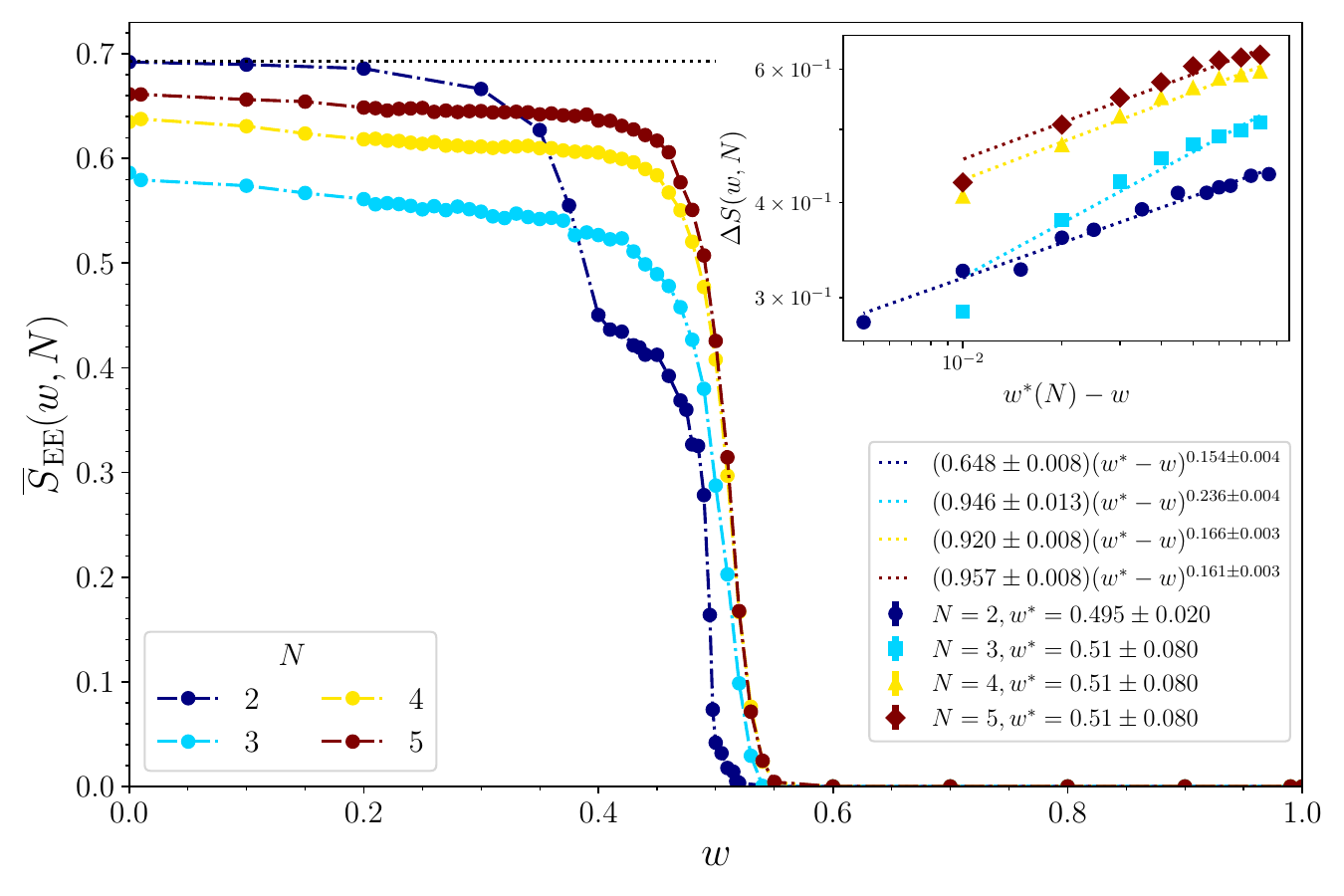}
\caption{
Mean entropy $\Sbar(w,N)$ of the last qubit vs $w$ for $2\le N\le 5$ and competing targets $|\Psi_f^{(1)}\rangle=|{\rm GHZ}\rangle_N$ and 
$|\Psi_f^{(2)}\rangle=|{\rm GHZ}\rangle_{N-1}\otimes|0\rangle$, with $|\Psi(0)\rangle=|0\dots0\rangle$.
Pulse and stopping parameters are as in Fig.~\ref{fig2}. The dotted line marks $\ln 2$. The inset shows fits to Eq.~\eqref{criticalEE}.
}
\label{fig4}
\end{figure}

\emph{Entanglement transition in larger systems.---}While the above $N=2$ results establish the mechanism of competing active feedback objectives for the transition, important questions are whether this mechanism survives for larger $N$ and whether the transition qualitatively changes as the Hilbert space grows. 
For simplicity, we start with all qubits in state $\ket0$. The targets are the $N$-qubit GHZ state $|\Psi_f^{(1)}\rangle=|{\rm GHZ}\rangle_N$ and $|\Psi_f^{(2)}\rangle=|{\rm GHZ}\rangle_{N-1}\otimes|0\rangle$. 
For up to five qubits, using again the cost-update predictor of Ref.~\cite{Morales2024}, 
Fig.~\ref{fig4} shows the averaged entropy of the last qubit. 
Neither the position nor the width of the drop changes appreciably between $N=3$ and $N=5$.
Clearly, the entanglement transition persists for larger systems. 
The inset of Fig.~\ref{fig4} shows fits to Eq.~\eqref{criticalEE} yielding estimates for the 
effective exponent $\alpha$.

\textit{Discussion and conclusions.---}Competing objectives provide a control parameter for entanglement transitions in
active quantum dynamics. The transition separates a high-entanglement
phase, in which the controller can generate maximal
entanglement with nonzero probability, from a low-entanglement phase, where
no sequence of measurement outcomes can produce maximal
entanglement under the given feedback rules. The transition appears already for two qubits with fixed
measurement resources, persists for nonorthogonal targets and larger systems, and follows from changes in the preferred feedback operations. Our weak-measurement theory makes this mechanism explicit. It motivates tests in other active protocols with competing objectives \cite{Sivak2022,Liu2022a,Friedman2023,Herasymenko2023,Ravindranath2023,Hauser2024}, and experiments that change the controller's priorities while leaving the measurement apparatus fixed.
Extending our theory to the full finite-pulse case and to larger systems will be an important next step.

Remarkably, even with the targets, their relative weights, and all resources fixed, one can drive the system across the entanglement transition by changing only the classical predictor~\cite{SM}. The dephasing lens acts solely on the predicted states, while every realized measurement outcome remains fully resolved. This observation connects to adaptive unravelings that optimize trajectory entanglement \cite{Vovk2022} and to approaches relating measurement records and classical models to learnability and post-measurement entanglement \cite{Ippoliti2024,Garratt2024}. In our case, the classical model enters the feedback loop and thereby shapes the very ensemble of quantum trajectories whose entanglement we measure. This raises an intriguing question for many-body systems: Can a classical model be too crude to predict the entanglement of individual quantum trajectories but nevertheless control the entanglement phase of the ensemble? 

\emph{Data availability.---}The data behind the figures in this work will be made available at Zenodo \cite{Zenodo}.

\begin{acknowledgments} 
We acknowledge funding by the Deutsche Forschungsgemeinschaft (DFG, German Research Foundation) under Grant No.~277101999, TRR 183 (project B02), under Germany's Excellence Strategy - Cluster of Excellence Matter and Light for Quantum Computing (ML4Q) EXC 2004/2 - 390534769, and under Grants No.~EG 96/14-1 and GO 1405/7-1. 
S.~M.~acknowledges support from the project Entwicklungspartnerschaft Ionenfallen-Quantencomputer in
NRW (EPIQ), funded by the Ministerium f\"ur Kultur und Wissenschaft des Landes Nordrhein-Westfalen (MKW NRW). The authors gratefully acknowledge computing time on the supercomputer JURECA~\cite{JURECA} at Forschungszentrum Jülich under grant no.~eqip. For the construction of the weak-measurement theory,
OpenAI (ChatGPT Astra 6.3) has been used to assist in classifying click trajectories and the associated entropy steps.
\end{acknowledgments}

\bibliography{biblio}
\newpage
\clearpage
\appendix
\section*{End Matter}
\setcounter{equation}{0}
\setcounter{figure}{0}
\renewcommand{\theequation}{A\arabic{equation}}

Here, we provide details on the weak-measurement theory for two qubits presented in the main text. 
For concreteness, we consider the initial state \eqref{initstate}, with the population imbalance $d$ and 
transverse polarization $u$ of qubit~1 defined by 
\begin{equation}\label{dudef}
d=1-2a,\quad u=2\sqrt{a(1-a)},
\end{equation}
and the targets \eqref{targets}. 
Proofs of the statements below are given in the SM~\cite{SM}.
Increasing the weight $w$ of the product target can first delay maximal entanglement and then prevent it
altogether, even though the click rate is independent of $w$.
Each threshold below is a weight at which, for some class of states, the controller
replaces a transverse coupling axis on one of the system qubits by the $z$ axis. 

\emph{Feedback rule.---}For system Pauli operators $A_{n=1,2}=\sigma_n^{\gamma_n}$
and $\theta=J\delta t$, the Kraus operators $M_{\xi,\eta}$ in Eq.~\eqref{update}
are, up to phases and outcome relabeling, given by
\begin{align}\label{eq:kraus}
\begin{split}
 M_{0,\eta}&=\frac{1}{\sqrt2}\left(\cos^2\theta\, \id-\eta\phi\sin^2\theta\, A_1A_2\right),\\
 M_{1,\eta}&=-\frac{i\sin\theta\cos\theta}{\sqrt2}(A_2+\eta\phi \,A_1),
\end{split}
\end{align}
where $\phi=1$ for equal and $\phi=i$ for different detector axes. 
For every choice of axes, a click ($\xi=1$) occurs with probability $\nu=(1/2)\sin^2(2\theta)$. 
For $\phi=1$, a click projects the state onto the eigenspace of
$A_1A_2$ with eigenvalue $\eta$. For $\phi=i$, it applies one of two
equiprobable unitary kicks $e^{i\eta(\pi/4)A_1A_2}$. In both cases,
the operation $A_2$ follows. Averaged over the outcomes $\eta=\pm$, the post-click state is
$\bar\rho_{\rm click}=(A_1\rho A_1+A_2\rho A_2)/2$ for both values
of $\phi$. The predictor in Ref.~\cite{Morales2024} then scores the couplings $K=(K_1,K_2)$
in Eq.~\eqref{steeringop} by
\begin{equation}\label{eq:implemented}
 g_K=\begin{cases}
 {\cal C}_w(\bar\rho_{\rm click}(K)),&\phi=i,\\
 \sum_\eta q_\eta(K)\, {\cal C}_w(\rho_\eta(K)),&\phi=1,
 \end{cases}
\end{equation}
where $q_\eta$ is the probability of sign $\eta$ given a click and
$\rho_\eta$ the corresponding state. For mixed $\rho$, we use
$\langle\Psi_f^{(j)}|\rho|\Psi_f^{(j)}\rangle$ and the RDMs of $\rho$ in Eqs.~\eqref{costfct1} and \eqref{costfct2}.
By convexity of the local cost, a kick never scores higher than the measurement with the same system axes. Two operations tie if their scores coincide.

\emph{What limits entanglement.---}For a kick with the $z$ axis on qubit~1, both normalized updates above are unitary and commute with $Z_1=\sigma_1^z$. (We analogously define $X$ and $Y$.) For unequal populations $a$ and $1-a$ on qubit~1, a $Z_1A_2$ measurement can tie this kick only if its click sign is deterministic. A click then acts as $A_2$ up to a phase, and a no-click outcome leaves the state unchanged. Thus, all minimizing $Z_1$ operations preserve the populations. Since the entropy of a qubit cannot exceed that of its populations, every
trajectory starting from Eq.~\eqref{initstate} has entropy $\SEE$ reaching at most the binary entropy $h(a)$,
\begin{equation}
 \SEE\le h(a)=-a\ln a-(1-a)\ln(1-a).
 \label{eq:hbound}
\end{equation}
This conclusion holds for arbitrary pulse strength as long as the controller keeps $Z$ on qubit~1. 
For $a\ne 1/2$, maximal entanglement thus requires a transverse axis ($X$ or $Y$) on qubit~1.

For any state in which qubit~1 has populations $a$ and $1-a$, the
kick scores for $Z$ and $X$ on qubit~1 then satisfy, see
Eqs.~\eqref{costfct1}, \eqref{costfct2}, \eqref{dudef} and \eqref{eq:implemented}, the relation
\begin{align}
 &g_{(Z,A_2)}-g_{(X,A_2)}=\frac{d}{4}[w_0(a)-w]
 -\frac{1-p}{8}\langle X_1\rangle^2 \notag\\
 &\quad +\frac{p}{4}(1-w)\langle X_1X_2\rangle
 +\frac{p}{4}(1-2w)\langle Z_1Z_2\rangle,\label{eq:axisgap}
\end{align}
and likewise with $Y$ in place of $X$.  The difference does not
depend on the axis chosen for $A_2$ on qubit~2. For $0\le a<1/2$,
the contribution of the population imbalance $d$ of qubit~1
to the score difference changes sign at $w_0(a)$ in Eq.~\eqref{eqw0}.
Below $w_0(a)$, this contribution favors a transverse
axis, whereas above $w_0(a)$, it favors $Z$.
Keeping $Z$ retains the imbalance $d$ in the mean click state,
which the local purity term in Eq.~\eqref{costfct2} penalizes and the terms linear in $w$
reward. A polarization of qubit~1 along the transverse axis favors
$Z$, which erases it in the mean. 
A positive correlation $\langle X_1X_2\rangle$ favors $X$ over $Z$ on qubit 1 by enhancing constructive interference between the $|01\rangle$ and $|10\rangle$ components in the 
predicted Bell overlap. In the $A_1\rho A_1$ term of $\rho_{\rm click}$, a transverse axis reverses the parity $Z_1 Z_2$, whereas $Z$ preserves it. For $w<1/2$,
the parity term therefore favors $Z$ for odd parity and a transverse axis for even parity.

\emph{Ideal click model.---}In the weak-measurement limit at fixed $\Gamma=J^2\delta t$ \cite{Wiseman2010}, we have
$\theta^2=\Gamma\delta t$ and $\nu=2\Gamma\delta t+O(\delta t^2)$. Thus, as $\delta t\to0$, clicks form a Poisson process of rate $2\Gamma$ until stopping. Without a click, both signs $\eta=\pm$ have probabilities $1/2+O(\theta^2)$ and produce opposite state increments to order $\theta^2$, see Eq.~\eqref{eq:kraus}. Their mean
and variance are of order $\theta^4$ per cycle; over a fixed time $t$, the accumulated drift and variance thus vanish as $(t/\delta t)\theta^4=\Gamma^2t\delta t$. This motivates an ideal click model in
which the state changes only at clicks. We choose uniformly among tied operations with the lowest score.

\emph{The transition for $a=0$.---}Starting from $\ket{10}$, a kick
with axes $(Z,X)$ or $(Z,Y)$ rotates qubit~2 by a quarter turn
to the equator and preserves the product form. A transverse axis
on qubit~1 instead produces maximal entanglement, since the
controller keeps the axis on qubit~2 perpendicular to its
polarization and each Pauli operator then takes its local input to
an orthogonal state. At $\ket{10}$, the only nonzero expectation
value in Eq.~\eqref{eq:axisgap} is $\langle Z_1Z_2\rangle=-1$, and
a transverse axis would produce an even-parity state orthogonal to
the Bell target. The switch to $Z$ occurs at
\begin{equation}
 w_1=\frac{1-3p}{2(1-2p)}.\label{eq:w1}
\end{equation}
On the equator, all three expectation values vanish, and the
switch occurs at
\begin{equation}
 w_2=w_0(0)=\frac{1-p}{2}.\label{eq:w2}
\end{equation}
For $0<p<1/3$, as assumed here, $0<w_1<w_2$. For $w<w_1$, the first click produces maximal entanglement, and
for $w_1<w<w_2$, the second click does. Increasing $w$ through $w_1$ thus delays maximal entanglement but does not prevent it. Clicks starting from $\ket{10}$ then remain within the set of 60 two-qubit stabilizer states, comprising 36 product and 24 maximally entangled states
 \cite{Aaronson2004,Dahlsten2006}.
For concreteness, we now assume $p=0.1$ and $F^\ast=0.99$. 
Below $w_2=9/20$, a maximally entangled state from which 
entanglement can no longer be lost is always reached. 
Above $w_2$, qubit~1 stays in $\ket1$ and qubit~2 is steered to the product
target, so that the entropy vanishes at all times. The competition
between the two targets thus drives a discontinuous transition of
the long-time mean entropy from $\ln2$ to zero at $w=w_2$, which
proves Eq.~\eqref{weakmeastheory}. 
The transition forms within a few clicks. The jump equals $\ln2$
after two clicks and is at least $(37/48)\ln2$ afterwards \cite{SM}. At time
$t>0$, it therefore exceeds this bound times the probability
$1-(1+2\Gamma t)e^{-2\Gamma t}$ of having at least two clicks. 
Trajectories with exactly two clicks alone guarantee a finite-time jump at $w_2$ for any fixed rule for resolving ties.

\emph{Thresholds for $0<a<1/2$.---}A first kick with
axes $(Z,X)$ or $(Z,Y)$ produces the binary entropy $h(a)$ in Eq.~\eqref{eq:hbound} since it
rotates qubit~2 in opposite directions for the two components of
the preparation. At preparation, $\langle Z_1Z_2\rangle=-d$,
and the $Y$ version of Eq.~\eqref{eq:axisgap} shows that the first crossing $w_1$ in Eq.~\eqref{eq:w1} decreases linearly
in $a$,
\begin{equation}
 w_1(a)=\frac{1-3p-2(1-p)a}{2(1-2p)} .\label{eq:preparation}
\end{equation}
After a $(Z,X)$ kick, all three expectation values vanish, and the
switch to $Z$ occurs at $w_0(a)$, which lies below $w_2$ by
$(1-p)a$. After a $(Z,Y)$ kick, $\langle Y_1Y_2\rangle=-\eta u$ with Eq.~\eqref{dudef}. Using the $Y$ version of Eq.~\eqref{eq:axisgap} and Eqs.~\eqref{eqw0} and \eqref{dudef}, we find that for positive correlation ($\eta=-1$), interference favors $Y$ up to $w_X(a)$ with 
\begin{equation}
 w_X(a)=\frac{dw_0+pu}{d+pu},\quad w_0(a)= \frac{(1-p)d}{2}. 
 \label{eqwX}
\end{equation}
We note that $w_X$ exceeds $w_2$ in Eq.~\eqref{eq:w2} by order $\sqrt a$ for small $a$. 
For $w>w_1(a)$, the two system-axis pairs $(Z,X)$ and $(Z,Y)$
and the two kick signs $\eta=\pm$ give four equally probable first-click outcomes. 
For negative $\langle Y_1Y_2\rangle$, the controller can still choose $X$, and hence three outcomes switch at $w_0(a)$
while only one switches at $w_X(a)$. This argument rationalizes 
our observation that $w_0(a)$ provides a good approximation for the ridge $\wcrit(a)$.

In the following discussion of the last route toward maximal entanglement, we assume $w_X(a)<1/2$.
The outcome responsible for $w_X(a)$ already attains the largest
transverse correlation $u$ allowed by the populations
of qubit~1, but it has $\langle Z_1Z_2\rangle=0$. For $w<1/2$, even
parity shifts the crossing further, see Eq.~\eqref{eq:axisgap}. The largest shift occurs for
the even-parity states
\begin{equation}
 |E_\pm\rangle=\sqrt{a}|00\rangle\pm\sqrt{1-a}|11\rangle ,
 \label{eq:Epm}
\end{equation}
which combine $\langle Z_1Z_2\rangle=1$ with the largest
transverse correlation, along $X$ for $\ket{E_+}$ and $Y$ for
$\ket{E_-}$. There, the crossing occurs at $w_E(a)$ in
Eq.~\eqref{eqwE}, 
\begin{equation}
 w_E(a) = \frac{dw_0+p(u+1)}{d+p(u+2)},
\end{equation}
and no state with the populations
of qubit~1 favors a transverse axis for $w>w_E(a)$. Hence, 
Eq.~\eqref{eq:hbound} holds on every trajectory at any pulse
strength. For $w_X(a)<w<w_E(a)$, three kicks can prepare $\ket{E_+}$,
and the positive outcome of an $X_1X_2$ measurement then
yields the Bell target. This last step requires
$a\ge a_F=1-(F^\ast)^2$, since the product-target overlap at
$\ket{E_+}$ is $\sqrt{1-a}$. For $a<a_F$, every state with
$\langle Z_1Z_2\rangle>0$ reachable while keeping $Z$ on qubit~1
in the click-only model already passes the product test, and the
last route closes at $w_X(a)$.

\emph{Product states.---}At $a=0$, no-click rotations can tilt
qubit~2 of $\ket1\ket\chi$ toward $\ket1$, so that
$\langle Z_1Z_2\rangle=-\langle\chi|\sigma^z|\chi\rangle>0$ and
a transverse axis on qubit~1 can win above $w_2$. The stopping test
limits this finite-pulse tail to $w\le w_S(a_F)$, where
\begin{equation}
 w_S(a)=\frac{\frac12(1-p)+pd}{1+2pd}.
 \label{eqwS}
\end{equation}
For $a\ge a_F$, the same crossing applies to qubit~2 in the product
states $(\sqrt a\ket0+e^{i\varphi}\sqrt{1-a}\ket1)\ket1$, which
fail the stopping test. Above $w_S(a)$, the controller keeps both
axes along $Z$ and traps these states in product form. 
These trapped trajectories contribute zero entropy, but other trajectories can remain partially entangled, e.g., in the pair of states \eqref{eq:Epm}.

\emph{Finite pulses.---}At a given state, the scores are
independent of $\delta t$. For $a\ge a_F$, $w_X(a)<w<w_E(a)$ and $\nu>0$, clicks in the first four
cycles can yield the Bell target. Thus,
$w_E(a)$ still marks the loss of access to maximal entanglement if every operation tied for
the lowest score has nonzero probability. Intervening no-click
outcomes can lift ties. Since even a very small splitting
can decide the next operation, the probabilities of different
routes need not approach those of the click-only model as
$\delta t\to0$. Finite pulses thus leave the crossings at given
states unchanged, but they add displaced states and change the
probabilities of the routes, and with them the heights of the
entropy drops.

\end{document}


\title{Supplemental material:\\ Competing active steering objectives can drive entanglement transitions}

\author{Samuel Morales}
 \affiliation{J\"ulich Supercomputing Centre, Forschungszentrum J\"ulich, 52425 J\"ulich, Germany}

\author{Reinhold Egger}
\affiliation{Institut f\"ur Theoretische Physik, Heinrich-Heine-Universit\"at, 40225 D\"usseldorf, Germany}

\author{Yuval Gefen}
\affiliation{Department of Condensed Matter Physics, Weizmann Institute, 7610001 Rehovot, Israel}

\author{Igor Gornyi}
\affiliation{\mbox{Institute for Quantum Materials and Technologies, Karlsruhe Institute of Technology, 76021 Karlsruhe, Germany} }
\affiliation{\mbox{Institut f\"ur Theorie der Kondensierten Materie, Karlsruhe Institute of Technology, 76128 Karlsruhe, Germany}}

\begin{abstract}
Here, we provide additional details and derivations for the results presented in the main text. Below, Eq.~(MX) refers to Eq.~(X) in the main text, and similarly for references to figures. Eq.~(AX) refers to the corresponding equation in the End Matter.
For numerical results, unless specified otherwise, a trajectory is tested after each completed cycle, beginning with the first, and retained at its first accepted target arrival or at the cutoff of 500 cycles. 
For a given parameter set, all 5000 trajectory realizations enter the reported terminal averages. A trajectory that has not reached either target by the cutoff is not discarded. 
\end{abstract}
\maketitle 

\makeatletter
\def\@sectioncntformat#1{\csname the#1\endcsname}
\let\Hy@chapapp\Hy@chapterstring
\makeatother

\counterwithout*{equation}{section}
\setcounter{section}{0}
\setcounter{equation}{0}
\setcounter{figure}{0}
\setcounter{table}{0}
\setcounter{page}{1}

\renewcommand{\thesection}{S\arabic{section}}
\makeatletter
\def\@sectioncntformat#1{\thesection.\enspace}
\makeatother
\renewcommand{\theequation}{S\arabic{equation}}
\renewcommand{\thefigure}{S\arabic{figure}}
\renewcommand{\thetable}{S\arabic{table}}
\renewcommand{\thepage}{S\arabic{page}}
\renewcommand*{\theHsection}{S.\arabic{section}}
\renewcommand{\thesubsection}{\thesection.\arabic{subsection}}
\renewcommand*{\theHsubsection}{\theHsection.\arabic{subsection}}
\makeatletter
\renewcommand{\p@subsection}{}
\makeatother
\renewcommand*{\theHequation}{S.\arabic{equation}}
\renewcommand*{\theHfigure}{S.\arabic{figure}}
\renewcommand*{\theHtable}{S.\arabic{table}}

\section{Ideal click model: thresholds and bounds}
\label{sec1}

Here, we derive the entropy jump for two qubits in the ideal click
model, in which the state changes only upon a click, and establish which
bounds on entanglement survive at finite pulse strength. Although the accumulated displacement due to no-click outcomes
vanishes in the weak-pulse limit, arbitrarily small displacements can
lift exact score degeneracies and thereby change the subsequent feedback
decisions. Thus, the ideal click model and the limit of vanishing pulse
duration in the finite-pulse protocol need not assign the same
probabilities to different trajectories.
Nevertheless, the model admits a complete derivation, since its
reachable states form a finite set and the scores at a given state do
not depend on the pulse duration.  

We consider the two-qubit problem corresponding to the example in the main text, see Figs.~M2 and M3, with initial-state parameter $0\le a<1/2$. The following threshold results assume $w_X<1/2$ [Eq.~(A9)]. For $w>w_E$ [Eq.~(M12)], every trajectory satisfies $\SEE\leq h(a)$ [Eq.~(A4)] at any pulse strength. For $a\geq a_F=1-(F^\ast)^2$, the four-click route in Sec.~\ref{sec3} makes $w_E$ the exact threshold. For $a<a_F$, the ideal click model loses access at  $w_X$ instead. Finite pulses can raise this weight by less than $w_E-w_X$, an amount of order $p^2$ for small $a$. Specifically, we use the preparation in Eq.~(M8),
\[
\ket{\Psi(0;a)}=\sqrt a\ket{00}+\sqrt{1-a}\ket{10},
\]
and the Bell and product targets $(\ket{01}+\ket{10})/\sqrt2$ and $\ket{11}$ in Eq.~(M9), respectively.
As in Eqs.~(A1) and (A4), we write 
\begin{eqnarray*}
d&=&1-2a,\quad u=2\sqrt{a(1-a)},\\
h(a)&=&-a\ln a-(1-a)\ln(1-a),
\end{eqnarray*}
assume $0<p<1/3$ and $1/\sqrt2<F^\ast<1$, and stop
when a target overlap exceeds $F^\ast$. We choose uniformly among
all operations with the lowest score unless specified otherwise.
We compare one-sided limits at isolated score crossings and
retain stopped states in the ensemble.

\emph{Minimizing operations.---}The Kraus operators follow by
projecting the product of the two commuting factors
$\cos\theta\,\id-i\sin\theta\,A_n\tau_n^{\beta_n}$ onto the
detector Bell basis, with $\theta=J\delta t$ and
$A_n=\sigma_n^{\gamma_n}$. In the sum over the two click signs $\eta=\pm$,
 cross terms cancel out, giving
$\sum_{\eta}M_{1,\eta}^\dagger M_{1,\eta}=\nu\id$ with
$\nu=\sin^2(2\theta)/2$. The relative phase $\phi$ of the two
terms in the Kraus operators is $i$ for kicks and $1$ for
measurements, up to outcome relabeling, see Eq.~(A2).

We write the reduced states as
$\rho_1=(\id+\mathbf r\cdot\boldsymbol\sigma)/2$ and
$\rho_2=(\id+\mathbf s\cdot\boldsymbol\sigma)/2$, 
with Bloch vectors $\mathbf r$ and $\mathbf s$. Here, $\boldsymbol \sigma$ is a vector formed by the three Pauli matrices. We also
introduce 
\begin{equation}\label{Tdef}
T_{kl}=\langle\sigma_k\otimes\sigma_l\rangle.
\end{equation}
For a kick with system axes $\sigma_i$ on qubit~1 and
$\sigma_j$ on qubit~2, the predictor evaluates the cost on
the mean click state $(A_1\rho A_1+A_2\rho A_2)/2$. Its local
Bloch vectors are $r_i\hat e_i$ and $s_j\hat e_j$, with unit vectors $\hat e_i$ along the corresponding axis, and its
diagonal correlations are $(\delta_{ik}+\delta_{jk}-1)T_{kk}$.  
Employing Pauli operators 
$(X,Y,Z)$ as introduced in the End Matter, and
using the target projectors $(\id+X_1X_2+Y_1Y_2-Z_1Z_2)/4$
and $(\id-Z_1-Z_2+Z_1Z_2)/4$ in the cost function of Eqs.~(M1) and (M6), evaluated on the mean click state as in Eq.~(A3), 
we obtain the kick score
\begin{align}\label{S6}
\begin{split}
 8g^{\rm kick}_{ij}&={\rm const}+D_i(\mathbf r)+D_j(\mathbf s),\\
 D_k(\mathbf v)&=(1-p)v_k^2-2p(1-w)T_{kk},\quad k=x,y,\\
 D_z(\mathbf v)&=(1-p)v_z^2+2wv_z+2p(1-2w)T_{zz},
\end{split}
\end{align}
where the constant does not depend on the axes. 
The difference $[D_z(\mathbf r)-D_x(\mathbf r)]/8$ between 
the $Z$ and $X$ kick scores on qubit~1 reduces to Eq.~(A5) 
for $r_z=-d$, and likewise for $Y$.

At the same axes, a measurement has the same mean output as the
kick. Since the global cost is linear and the local cost is
quadratic in the state, the measurement score exceeds the kick
score by $(1-p)/8$ times the sum of the variances of the two
Bloch vectors over the click signs. The scores therefore
coincide precisely when all outcomes of nonzero probability
give identical one-qubit marginals. The projection onto
$\sigma_i\otimes\sigma_j=\eta$ occurs with probability
$(1+\eta T_{ij})/2$. It leaves the components
$(r_i+\eta s_j)/(1+\eta T_{ij})$ and
$(s_j+\eta r_i)/(1+\eta T_{ij})$ along the selected axes, and
the other components vanish. A measurement thus ties the kick
if and only if
\begin{equation}
 r_i=T_{ij}s_j,\qquad s_j=T_{ij}r_i.
 \label{eq:S7}
\end{equation}
These conditions include deterministic measurements, for which $T_{ij}^2=1$.

\emph{Why maximal entanglement persists at $a=0$.---}Each click maps a stabilizer state to a stabilizer state,
since the kicks are Clifford unitaries and the measurements
are Pauli projections followed by a local Pauli operation.
Two distinct stabilizer states differ in at least one definite Pauli
outcome, which has probability zero or $1/2$ in the other state.
Their overlap is therefore at most $1/\sqrt2$, and only the
targets pass the stopping test.

For $a=0$, Eq.~\eqref{S6} gives the crossing $w_1$ [Eq.~(A6)] 
at $\ket{10}$ and the crossing $w_2$ [Eq.~(A7)] once qubit~2 
has reached the equator. For $w<w_2$, aligning an axis with an equatorial
polarization raises the score by at least $(1-3p)/8$ relative
to the perpendicular transverse axis. At the north pole, both
transverse axes likewise beat $Z$. At a south pole, the comparison
reduces to these two crossings. Thus, the
minimizing axes are perpendicular to both local polarizations with
one exception. At $\ket{10}$ or $\ket{01}$, the qubit in $\ket1$
can retain $Z$. In this case, the other qubit moves to the equator
and the next click entangles. Thus, every active product state
reaches maximal entanglement within two clicks.

On a maximally entangled state, $\mathbf r=\mathbf s=0$, and
Eq.~\eqref{S6} shows that the controller chooses, on each qubit,
the axis with the largest of the three quantities
\begin{equation}
 (1-w)\langle X_1X_2\rangle,\
 (1-w)\langle Y_1Y_2\rangle,\
 -(1-2w)\langle Z_1Z_2\rangle .
 \label{eq:em-protected}
\end{equation}
For the reachable states, the three observables $X_1X_2$,
$Y_1Y_2$, and $-Z_1Z_2$ have expectations $0$ or $\pm1$,
and the product of any two is the third.
Two expectations equal to $+1$ identify the Bell target.
If exactly one equals $+1$, both axes are fixed by that correlation.
Every click then acts as a local Pauli operation and preserves the
correlation. If none equals $+1$, at least two vanish. Measuring
one of the corresponding Pauli products is a minimizing choice
and gives the favored sign with nonzero probability.

A Pauli product measurement on a maximally entangled input
leaves both local polarizations zero. A kick taking such an input
to $\ket{11}$ would require two transverse axes, as follows by
applying its inverse to $\ket{11}$. The input would then have odd
parity, so that $-\langle Z_1Z_2\rangle=1$ already protects its
entanglement. Thus, the product target is inaccessible and every
unprotected state has a path to permanent maximal entanglement.
Finiteness of the set of stabilizer states~\cite{Aaronson2004,Dahlsten2006} gives a positive lower bound, uniform over the active
states, on the probability of entering the protected set within
a bounded number of clicks. Iterating this bound shows that the probability
of remaining outside this set tends to zero. For $w>w_2$, the controller
keeps $Z$ on the qubit in $\ket1$. At each visit to the equator,
one of the four equally probable choices of axis and sign takes
the other qubit to $\ket1$. The remaining choices leave it on
the equator or return it there one click later. Thus, the product
target is reached with probability one.

\emph{How quickly the jump develops.---}Just below $w_2$, the second click produces maximal entanglement.
Above $w_2$, the entropy stays zero. Thus, the deficit of the jump
from $\ln2$ after any further clicks equals $\ln2$ times the
probability of a product state just below $w_2$. We bound this
probability by conditioning on the state three clicks before
observation. To that end, we group the product states by their two polarization axes, up to
interchange of the qubits and of $X$ and $Y$. We then write $P_{ZZ}$ for
opposite poles, $P_{ZX}$ for a pole and an equatorial state,
$P_{XY}$ for different equatorial axes, and $P_{XX}$ for two
identical equatorial states. Among maximally entangled states,
only those without a positive entry in Eq.~\eqref{eq:em-protected}
can return to a product. We now write $U_0$ if all three entries vanish,
$U_X$ if the only negative entry is transverse, and $U_Z$ if it
is longitudinal. For $w_1<w<w_2$, the table in Eq.~\eqref{eq:em-last-three} below gives the one-click probabilities.
For example, $(2U_0+U_X)/4$ assigns probabilities $1/2$ and $1/4$ to $U_0$ and $U_X$. The missing
probability goes to states that remain maximally entangled.
The last column, $b_3$, gives the probability of a product
state after three clicks from each input.
\begin{equation}
\begin{array}{c|c|c}
 \text{Input}&\text{After one click}&b_3\\ \hline
 P_{ZZ}&P_{ZX}&11/48\\
 P_{ZX}&(2U_0+U_X)/4&11/144\\
 P_{XY}&(2U_0+U_Z)/4&5/36\\
 P_{XX}&U_X/2&0\\
 U_X&P_{XX}/4&1/32\\
 U_Z&P_{ZZ}/4&0\\
 U_0&\begin{gathered}
 (2P_{ZX}+P_{XY})/9\\[-2pt]
 {}+U_0/3+(2U_X+U_Z)/18
 \end{gathered}&61/432
\end{array}
\label{eq:em-last-three}
\end{equation}
To obtain the product-state rows apart from $P_{ZZ}$, we choose
one of the two perpendicular axes on each qubit, where measurement
and kick tie for each pair. The product of the two initial
polarization operators retains a definite eigenvalue, with its
sign reversed by the click. For each chosen pair, the kick
and the measurement realize the two different pairings of
the remaining axes. For different initial axes, one pairing
has no diagonal correlation. The other has a single diagonal
correlation of either sign with equal probability.
For identical initial equatorial states, the reversed correlation
is negative and half the choices give a second diagonal correlation.

Next we note that for a maximally entangled input, each axis pair with perfect
correlation or anticorrelation gives a local Pauli operation.
For the other pairs, a kick produces a product state, see
Eq.~\eqref{eq:em-kicklength} below, and a measurement
preserves maximal entanglement. Thus, in $U_X$ and
$U_Z$, two of the four allowed pairs can produce a product
state. Only the kick does so, giving probability $1/4$.
Every remaining outcome reverses the negative correlation and
protects the entanglement. In $U_0$, all nine pairs tie. Three
pairs act locally. For the other six, kicks give products
on different axes and measurements give one diagonal
correlation of either sign. The three possible axes of this
correlation occur equally often.

Let $\mathsf P$ denote the transition matrix among the seven classes
in Eq.~\eqref{eq:em-last-three}, with rows giving the
probabilities from each input and with the missing weight
assigned to the protected states, which contribute zero to
the product probability. The column $b=(1,1,1,1,0,0,0)^\top$
indicates the product classes. Then $b_3=\mathsf P^3 b$ gives the last
column. In particular, starting at $\ket{10}$, the second click
gives $U_0$ or $U_X$ with probabilities $1/2$ and $1/4$.
Thus, the probability of restoring separability at the third
click is
\[
 \frac12\cdot\frac13+\frac14\cdot\frac14=\frac{11}{48}.
\]
This is the largest entry in the last column. Since every
row sum of $\mathsf P$ is at most one, the maximum component of
$\mathsf P^n b$ cannot increase for $n\ge3$. Thus, the jump at $w_2$
is at least $(37/48)\ln2$ after any number of clicks greater
than two.  At time $t>0$, let us now average the jump over a Poisson distribution of mean
$\mu=2\Gamma t$, with $\Gamma=J^2\delta t$.
The jump vanishes for zero or one click, and equals $\ln2$
for two clicks. Thus, the jump at $w_2$ satisfies
\begin{equation}
 \begin{split}
 &\overline S_{\rm EE}(t,w_2^-)-\overline S_{\rm EE}(t,w_2^+)
 >\frac{37}{48}\big[1-(1+\mu)e^{-\mu}\big]\ln2
 \end{split}
 \label{eq:em-timejump}
\end{equation}
for all $t>0$. Since every minimizing choice produces maximal entanglement after exactly two clicks just below $w_2$, the two-click histories alone guarantee a jump of at least $e^{-\mu}\mu^2\ln 2/2$, independently of how ties are resolved.

\emph{Mean entropy after two clicks.---}For $0<a<1/2$, the initial polarization of qubit~1 is in
the $XZ$ plane. Since the $X$ polarization raises the score for $X$ 
relative to $Y$, the first crossing is between $Z$ and $Y$, at
$w_1(a)$ [Eq.~(A8)]. We now consider $w>w_1(a)$. The four first-click outcomes
from the two $(Z,X)$ and $(Z,Y)$ kicks and their two signs
give entropy $h(a)$ but can lead to different
choices at the next click. After a $(Z,X)$ kick, the Bloch
vector of qubit~2 is along $Y$, and $T_{yy}=0$. After a
$(Z,Y)$ kick, the vector is along $X$, and $T_{yy}=-\eta u$.
In both cases $T_{xx}=T_{zz}=0$, and qubit~1 has no transverse
polarization. The crossings obtained from Eq.~\eqref{S6} are at $w_0(a)=(1-p)d/2$ [Eq.~(M11)] for the zero- 
and negative-correlation branches, and at $w_X(a)=(dw_0+pu)/(d+pu)$ [Eq.~(A9)]  for the
positive-correlation branch.

Below the crossing for each outcome, the minimizing axis pairs
are $(X,X),(X,Z),(Y,X),(Y,Z)$ for zero correlation, $(X,Z)$ for
negative correlation, and $(Y,Y)$ for positive correlation.
Both selected Bloch components vanish, so that the measurement
and kick tie. For either possible measurement sign $\eta=\pm$, each
reduced state is maximally mixed. To compute the entropy of
a kick, note that the rotation through $\pm\pi/2$ generated by
$\sigma_i\otimes\sigma_j$ preserves $\sigma_i\otimes\id$ and
maps the other two local Pauli operators to products with
$\sigma_j$ on qubit~2. Hence, the output Bloch vector of
qubit~1 obeys
\begin{equation}
 |\mathbf r'|^2=\langle\sigma_i\otimes\id\rangle^2+
 \sum_{k\ne i}\langle\sigma_k\otimes\sigma_j\rangle^2 .
 \label{eq:em-kicklength}
\end{equation}
The length $|\mathbf r'|$ vanishes except for the $(X,X)$
and $(Y,Z)$ kicks on the zero-correlation branch. There, it equals $u$.
These exceptions have total probability $(1/2)(2/8)=1/8$.
Once $w$ exceeds the crossing for a given first-click outcome,
only kicks with first axis $Z$ minimize the score, and their
second-qubit axes are perpendicular to the common equatorial
axis of the conditional states. The same formula gives unit length.
Thus, the mean entropy immediately after the second click is
\begin{align}
 \langle S_{\rm EE}\rangle_2
 &=\frac{5\ln2+h((1+u)/2)}{8}
   \Theta(w_0-w)\notag\\
 &\quad+\frac{\ln2}{4}\Theta(w_X-w),
 \label{eq:em-secondmean}
\end{align}
where $\Theta$ is the Heaviside step function. Moreover, $w_0$ and $w_X$ refer to the preparation $a$, and isolated ties at the crossings are excluded. As $w$ increases through
$w_0$, the probability of maximal entanglement at the second
click falls from $7/8$ to $1/4$. Above $w_X$, the second click
restores separability for every trajectory. Since a single
click gives $h(a)$ throughout this interval, the two drops in
Eq.~\eqref{eq:em-secondmean} multiplied by $e^{-\mu}\mu^2/2$
give the leading changes in the mean entropy at short times.
Thus, $w_0$ controls the larger of the two drops, while
$w_X$ closes the two-click route to maximal entanglement.

\emph{The bound at arbitrary pulse strength.---}A measurement can minimize
the score only if it ties the kick with the same axes. For first 
axis $Z$ and $r_z=-d\ne0$, Eq.~\eqref{eq:S7} then requires $T_{zj}^2=1$: 
the click sign is deterministic, and the click and no-click updates 
preserve the populations of qubit~1, as do the unitary kicks with first 
axis $Z$. Since dephasing qubit~1 in the $Z$ basis cannot decrease 
its entropy, $S_{\rm EE}\le h(a)$ [Eq.~(A4)] holds as long as the 
controller keeps $Z$ on qubit~1.
We now write the state as
\begin{equation}
 \sqrt a\ket0\ket{\chi_0} +\sqrt{1-a}\ket1\ket{\chi_1},
 \label{S8a}
\end{equation}
with normalized conditional states $|\chi_{0,1}\rangle$ on qubit~2 (including their relative phase).
For $A=X,Y$, the matrix element of $A$ between these states has
modulus at most one. Hence, $|\langle X_1X_2\rangle|\le u$
and likewise for $Y$. Dropping the nonpositive transverse
polarization term and using $|T_{zz}|\le1$ gives, see Eq.~(A5),
\begin{align}
 4[g_{(Z,A_2)}-g_{(X,A_2)}]
 &\le d(w_0-w)
\notag\\
&
 +p(1-w)u+p|1-2w|.
 \label{eq:em-allpulses}
\end{align}
For $w\le1/2$, the right-hand side can be represented as
$[d+p(2+u)](w_E-w)$ with 
\[
w_E(a)=\frac{dw_0+p(u+1)}{d+p(u+2)},
\] 
see Eqs.~(M12) and (A11).
The even-parity state $\ket{E_+}$ [Eq.~(A10)], where 
\begin{equation}\label{epm}
\ket{E_\pm}=\sqrt a\ket{00}\pm\sqrt{1-a}\ket{11},
\end{equation}
saturates the bound. We henceforth assume $w_X<1/2$. In that case,
$w_X<w_E<1/2$ holds because of
\[
w_E-\frac12=\left(w_X-\frac12\right)\frac{d+pu}{d+p(2+u)}.
\]
To check the bound beyond $1/2$, where
the parity term changes sign, we use $w_X<1/2$ to obtain
\[
 d>(1-p)d^2+pu
 =(1-p)(1-u^2)+pu>p(2-u).
\]
The last inequality follows from $1-p>2p$ and $u<1$.
For $w\ge1/2$, the slope of the bound is therefore
$-d+p(2-u)<0$. For $w>w_E$, the controller must keep
$Z$ on qubit~1, which preserves the populations required for
the same argument at the next cycle. Thus, $S_{\rm EE}\le h(a)$
on every trajectory at any pulse strength.

\emph{Product states.---}At $a=0$, a trajectory that has kept $Z$ on qubit~1 is in a
product state $\ket1\ket\chi$. Let us write
$z=\langle\chi|\sigma^z|\chi\rangle$. Then the longitudinal
correlation is $-z$ and the transverse correlations vanish.
The switch on qubit~1 occurs at
\begin{equation}
 w_\perp(z)=w_2-\frac{p^2z}{1-2pz}.
 \label{eq:em-productgap}
\end{equation}
For the polar product state
$(\sqrt a\ket0+e^{i\varphi}\sqrt{1-a}\ket1)\ket1$, see Eq.~\eqref{S8a},
interchanging qubits gives the same comparison on qubit~2
with $z=-d$. Both transverse axes on that qubit lose to $Z$
above $w_S(a)=w_\perp(-d)$ [Eq.~(A12)].
For this product, the transverse diagonal correlations
vanish. By Eq.~\eqref{S6}, on qubit~1 the score
difference for $Z$ relative to either transverse axis is
at most $d[w_0-w+p(1-2w)]/4$. The zero of this upper bound
is $(w_0+p)/(1+2p)$, which does not exceed $w_S(a)$:
substitution of $w_\perp(-d)$ gives the nonnegative
difference
\[
 w_S-\frac{w_0+p}{1+2p}
 =\frac{(1-d)[(1-2p)(1+p)+2pd(1-p)]}
 {2(1+2p)(1+2pd)}.
\]
Thus, for $w>w_S(a)$, both qubits retain $Z$ and separability
is preserved.

\section{Loss of access to maximal entanglement and competing entropy drops}\label{sec2}

In this section, we establish which sequences of outcomes can reach maximal entanglement.
We compare the entropy drops at the closure of such routes with the loss
due to the trapping of product states. We here assume $0<a<1/2$ and $w_X<1/2$ as in Sec.~\ref{sec1}.

\emph{The last route for $a<a_F$.---}Consider the family of states in Eq.~\eqref{S8a} where the
two conditional states of qubit~2 are eigenstates of the same Pauli operator. They can coincide or be orthogonal.
The preparation belongs to this family, with
$\ket{\chi_0}=\ket{\chi_1}=\ket0$. Suppose now that the first axis is $Z$.
For kick outcome $\eta$, the two conditional states transform with $U_+$ and $U_-$, respectively, where
\begin{equation}
 U_\pm=(\sigma_j\pm i\eta\,\id)/\sqrt2.
\end{equation}
Each maps Pauli eigenstates to Pauli eigenstates, and
$U_+^\dagger U_-$ is proportional to $\sigma_j$. Hence, both
images lie on the same Pauli axis, and the branch weights remain
$a$ and $1-a$. A tied measurement with first axis $Z$ is
deterministic, see Sec.~\ref{sec1}, and acts as $\sigma_j$
on qubit~2. Thus, every minimizing outcome with first axis $Z$
preserves the family.

A positive $\langle Z_1Z_2\rangle$ then requires
$\ket{\chi_1}=\ket1$ up to a phase. Indeed, equatorial
eigenstates give zero longitudinal correlation, and for
polar states, the component of weight $1-a>a$ fixes its sign.
The product overlap is then $\sqrt{1-a}$, so that for $a<a_F$,
such states have already stopped. At every active state of the family, the parity term
in the score difference obtained from Eq.~\eqref{S6} for $Z$ relative to $X$ or $Y$ on qubit~1
is therefore nonpositive for $w<1/2$.
Dropping it and the nonpositive transverse-polarization term
gives 
\begin{equation}
4(g_{(Z,A_2)}-g_{(X,A_2)})\le(d+pu)(w_X-w),
\end{equation}
and likewise for $Y$. For $w\ge1/2$, the full bound
in Eq.~\eqref{eq:em-allpulses} is already negative. Thus, above $w_X$, $Z$ is the unique first axis at
every active state of the family, and induction over the clicks
excludes maximal entanglement on every trajectory. Just below
$w_X$, a first $(Z,Y)$ kick with $\langle Y_1Y_2\rangle=u$
leaves both selected Bloch components zero, and the tied
$Y_1Y_2$ measurement has a maximally entangled positive outcome
[Eq.~\eqref{eq:em-secondmean}]. This proves the threshold at
$w_X$ for $0<a<a_F$ in the ideal click model. No-click rotations
can take the conditional states away from the Pauli axes, so
that this argument does not extend to finite pulse strength.

\emph{The last route for $a\ge a_F$.---}For $a\ge a_F$ and $w_X<w<w_E$, the second click gives a product
state. Its second qubit is either on the equator or at a pole.
Only the south pole gives a positive longitudinal correlation,
and there both transverse diagonal correlations vanish.
We first show that, for $0<p\le1/10$ and $F^\ast=0.99$,
a third click cannot produce maximal entanglement.
In this range, we have
$1-2w_0<u(1-w_0)$. Thus, $1-2w<u(1-w)$ for $w>w_X>w_0$.
The longitudinal term is then smaller than the transverse term
that sets $w_X$, so that qubit~1 retains $Z$ even at the south pole.
To prove the inequality at $w_0$, write it as
$1-2a<(1-p)[1+u(1-u)/2]$. It follows immediately for $2a\ge p$.
Otherwise, $a_F\le a<p/2$ gives $1/4<u<1/2$, and the right-hand
side exceeds $63/64>1-2a_F$.

Four clicks suffice throughout the range $0<p<1/3$ with
$w_X<1/2$ and $a\ge a_F$. The minimizing kicks with axes and signs
$(Z,Y,+)$, $(Z,Z,-)$, and $(Z,X,-)$ prepare $\ket{E_+}$ in Eq.~\eqref{epm}.
The first gives $\langle Y_1Y_2\rangle=-u$, so that the next axes
are $(Z,Z)$. The resulting product has both transverse polarizations
along $Y$, so that $X$ and $Z$ tie on qubit~2.
Neither of the first two intermediate states meets the stopping
criterion. After the first kick, the Bell-state overlap is at
most $1/\sqrt2$ and the product overlap is
$\sqrt{(1-a)/2}$. After the second, the state is a product
with qubit~2 on the equator. At $\ket{E_+}$, the product overlap $\sqrt{1-a}\le F^\ast$
allows steering to continue. The $X_1X_2$ measurement ties the
kick. Its positive outcome, of probability $(1+u)/2$, followed
by $X_2$, gives the Bell target.
The probabilities of the three specified kicks,
including their signs, are $1/4$, $1/2$, and $1/4$. The
measurement is chosen with probability $1/2$. Thus, this
sequence alone reaches the Bell target with probability
\begin{equation}
 \frac14\cdot\frac12\cdot\frac14\cdot\frac12
 \cdot\frac{1+u}{2}=\frac{1+u}{128}.
 \label{eq:em-four}
\end{equation}
Above $w_E$, maximal entanglement is excluded at any pulse strength, see Sec.~\ref{sec1}.

At finite pulse strength, the probability of following this
route in the first four consecutive cycles is $\nu^4(1+u)/128$
under the same uniform choice among exact ties. The target is retained
thereafter. Even for nonuniform choices, the route remains open
if every operation with the lowest score has positive probability.
In the ideal click model, for $0<p\le1/10$ and $F^\ast=0.99$,
increasing $w$ through $w_X$ thus changes the minimum number of
clicks from two to four.
Since the probability of at least $n$ clicks is $\mu^n/n!$ to
leading order in $\mu$, the short-time probability of reaching
maximal entanglement falls from order $\mu^2$ to order $\mu^4$.

\emph{Why the last route closes discontinuously.---}For fixed
$a$, the ideal click model has a finite set of states. Initially,
the state is an eigenstate of $Z_2$ with eigenvalue $+1$.
Suppose $R\ket\psi=\ket\psi$ for a signed Pauli product $R$.
If the measured product $P$ anticommutes with $R$, the
normalized projection acts on this state as
\begin{equation}
 \frac{\id+\eta P}{\sqrt2}\ket\psi=\frac{\id+\eta PR}{\sqrt2}\ket\psi .
\end{equation}
The operator on the right is unitary and, like a kick, permutes
signed Pauli products under conjugation. A commuting measurement
either has a definite sign or fixes a second independent Pauli
product, putting the state in the set of 60 two-qubit stabilizer states
\cite{Aaronson2004,Dahlsten2006}. Every other reachable state is fixed by
one of 30 signed Pauli products. Within the two-dimensional
eigenspace of that product, the permutations take the initial
Bloch vector $(u,0,2a-1)$ of qubit~1 to at most 24 orientations.
This gives at most $30\times24=720$ further states.

At each state, the scores are linear in $w$. Thus, only finitely
many crossings can change the transition probabilities. Between
crossings, the probability of ever reaching maximal entanglement
is constant. On the last interval where it is positive, it is
at least $1/4$ for $0<a<a_F$ by Eq.~\eqref{eq:em-secondmean},
and at least $(1+u)/128$ for $a\ge a_F$ by
Eq.~\eqref{eq:em-four}. It therefore jumps to zero at $w_X$
and $w_E$, respectively. For any positive observation time $t$, multiplication by the
Poisson probability of at least two or four clicks, respectively,
gives a positive lower bound on the probability of having reached
maximal entanglement by time $t$.

\emph{Entropy loss through product trapping.---}For $a\ge a_F$ and $w_E<w_S$, we now compare ideal click
processes just below and above $w_S$ [Eq.~(A12)], both with $w>w_E$.
Qubit~1 retains $Z$, so that the invariant family of Eq.~\eqref{S8a}
applies. Within this family, only the south-pole products
change their minimizing operations at $w_S$. To see this,
consider the conditional states of qubit~2 on a common
equatorial axis $k$. The $Z$ score component in Eq.~\eqref{S6}
on qubit~2 is zero. Its component along $k$ is at least
$1-3p>0$ for coinciding states, and $(1-p)d^2>0$ for
orthogonal states. The remaining transverse score is
proportional to $-T_{jj}$, see Eqs.~\eqref{Tdef} and \eqref{S6}, so that the minimizing set cannot
change with $w$ in this interval. At coinciding north poles,
both transverse axes win. For opposite poles, even parity
locks the two axes to $Z$ by Eq.~\eqref{eq:em-allpulses}
and symmetry. For odd parity, $s_z=d$ and $T_{zz}=-1$, 
and 
\[
d(w-w_0)>p(1-w)u+p(1-2w)
\] 
for $w>w_E$. Hence,
\begin{equation}\label{S17}
 D_z(\mathbf s)=(1-p)d^2+2wd-2p(1-2w)>2p(1-w)u.
\end{equation}
Both transverse scores in Eq.~\eqref{S6} reach at most the right-hand side of Eq.~\eqref{S17},
and their ordering is independent of $w$ because the
transverse polarizations vanish. Thus, only the south-pole
product comparison changes at $w_S$.

The two processes can therefore be taken to have identical
choices and outcomes up to their first visit to a south-pole
product. Above $w_S$, later entropy on such a history is
zero, while below it, the entropy is nonnegative. At the second click, the probability of this visit is $1/4$: the first-click branches of positive, zero, and negative transverse
correlation have weights $1/4$, $1/2$, and $1/4$, and give
the south pole at the second click with probabilities
$1/2$, $1/4$, and zero, respectively, by Eq.~\eqref{S6}.
The third click gives entropy $h(a)$ below $w_S$, since the
two conditional states become orthogonal. Thus, the mean
entropy drops by $h(a)/4$ after three clicks. Other click
counts cannot cancel this decrease, and the Poisson mean
drop at any $t>0$ is bounded from below by $e^{-\mu}\mu^3 h(a)/24$.

\emph{Which step is largest?---}Let $S_\infty(w)$ be the long-time
mean entropy of the ideal click model, retaining accepted states.
We compare the entropy drops 
\begin{equation}\label{entropy_drop}
    \Delta_v=S_\infty(v^-)-S_\infty(v^+)
\end{equation}
at each score crossing $w=v$. The long-time mean is taken with
the Poisson clock of the ideal click model, so that a periodic
closed class is averaged over its stationary distribution.

For fixed $a$, the calculation runs over the finite set of
states above. For each state, we find the crossings of the three
linear functions $D_k$ in Eq.~\eqref{S6} on each qubit. Between
consecutive distinct crossings, we choose uniformly among all
minimizing instruments, including measurements tied throughout
the interval. The sign probabilities are $1/2$ for a kick and
$(1+\eta T_{ij})/2$ for a measurement. We make every state passing
the strict overlap test absorbing. For each closed class, we
compute its stationary mean entropy and weight it by the
probability of reaching that class from $\ket{\Psi(0;a)}$.
This includes runs that never reach either target.

For $p=0.1$ and $F^\ast=0.99$, where $a_F=1-(F^\ast)^2=0.0199$, we have systematically compared all adjacent plateaus in $w$ within the ideal click model for different values of $a=0.001$, $0.002$, $\ldots, 0.3$. 
The largest absolute entropy jump was a drop at
\begin{align}
\begin{split}
 &w_0\quad \text{for}\quad a\le0.019, \\
 &w_E \quad \text{for}\quad 0.02\le a\le0.136,\\
 &w_S \quad \text{for}\quad a\ge0.137.
\end{split}
 \label{eq:S14}
\end{align}
Only $a$ was sampled on a mesh; between the sampled values, the assignment in Eq.~\eqref{eq:S14} is an interpolation.

\emph{Exchange of the two largest drops.---}The change near
$a=0.136$ occurs because two distinct jumps exchange order in
height.
We give the local calculation for the minimizing choices on either
side of $w_E$ and $w_S$ near this exchange. Denote the long-time
mean starting from $\ket{E_+}$ by $S_V$. Let $S_R$ be the average
of the two means starting from product states with $r_z=2a-1$ and
qubit~2 at the north or south pole. Below $w_S$, the south pole
restarts the same search as the north pole, giving $S_R=S_\infty$.
Above $w_S$, the south pole retains zero entropy, giving
$S_R=S_\infty/2$.

Let $S_C$ denote the mean after a first kick with
$T_{xx}=T_{yy}=0$, and $S_D$ the mean from a product state with
$r_z=2a-1$, $s_z=0$, and the transverse Bloch components on
different axes. The first kick gives zero, positive, or negative
transverse diagonal correlation with probabilities $1/2,1/4,1/4$.
The positive branch reaches the two poles with equal probabilities.
From the negative branch, one kick gives a product with aligned transverse polarizations. From this product class, the next click reaches $\ket{E_\pm}$ with probability $1/4$. Otherwise, one further click returns to the product class. 
Its long-time mean is therefore $S_V$.
From the zero-correlation branch, half of the outcomes lead
to the polar products and half to the equatorial product
class with mean $S_D$. From the $S_D$ class, half of the outcomes return to $S_C$. One quarter reach an even state with $T_{xx}=T_{yy}=0$ and conserved entropy $h(a)$. The remaining quarter reach an odd state with the same two vanishing correlations and return to the $S_D$ class on the next click.
These probabilities follow from minimizing
the two score components in Eq.~\eqref{S6} and counting
the signs of the minimizing operations. Thus, we arrive at the relations
\begin{align}
\begin{split}
 4S_\infty&=2S_C+S_R+S_V,\\
 2S_C&=S_R+S_D,\\
 4S_D&=2S_C+h(a)+S_D.
\end{split}
 \label{eq:S16}
\end{align}
Eliminating $S_C$ and $S_D$ gives
\begin{equation}
8S_\infty=5S_R+h(a)+2S_V.
\label{eq:852}
\end{equation}
Above $w_E$, the even states with populations $a$ and $1-a$
have $Z$ as the minimizing axis on both qubits by
Eq.~\eqref{eq:em-allpulses} and symmetry. Their entropy
is conserved, so that $S_V=h(a)$.
This yields $S_\infty=h(a)$ between the two steps and
$S_\infty=6h(a)/11$ just above $w_S$.

Since $w_S>w_E$ in this range of $a$, all trajectories on either
side of $w_S$ remain within the family of Eq.~\eqref{S8a}, where the two
conditional states of qubit~2 are either identical (up to a phase)
or orthogonal, so that the entropy is either zero or $h(a)$. Thus,
at $w_S$, the long-time probability of finding the qubits in a
product state jumps from zero to $5/11$. The controller produces a
sharp drop in the mean entropy even though maximal entanglement is
already inaccessible on both sides of the jump.

Just below $w_E$, the measurement at $\ket{E_+}$ and the kick are
equally likely. The measurement leads to long-time entropy $\ln2$.
The kick gives an odd state of the form
\begin{equation}
\frac{1}{\sqrt2} \bigl(\ket{01}+(u\pm id)\ket{10}\bigr).
\label{eq:S18}
\end{equation}
We denote its long-time mean by $S_I$, and that of the even state
\begin{equation}
 \sqrt{(1+u)/2}\ket{00}\pm i\sqrt{(1-u)/2}\ket{11}
 \label{eq:S19}
\end{equation}
by $S_Q$. In both states, all four transverse axis pairs minimize
the score, with a kick and a measurement tied for each pair. The
measurements lead to long-time entropy $\ln2$. From the odd state,
kicks with equal axes give the mean $S_V$, while those with
different axes give $h((1+u)/2)$ or $S_Q$ with equal probability. From
the even state, the corresponding kicks give $S_D$ or $S_I$,
respectively. We therefore obtain 
\begin{align}
\begin{split}
 2S_V&=\ln2+S_I,\\
 8S_I&=h((1+u)/2)+2S_V+4\ln2+S_Q,\\
 4S_Q&=2\ln2+S_D+S_I.
\end{split}
 \label{eq:S20}
\end{align}
Solving with $S_R=S_\infty$ gives
\begin{equation}
 S_\infty(w_E^-)=\frac{98\ln2+55h(a)+8h((1+u)/2)}{161}.
 \label{eq:S21}
\end{equation}
Hence, the two drops have the respective heights
\begin{equation}
\begin{split}
 \Delta_{w_E}&=\frac{98\ln2-106h(a)+8h((1+u)/2)}{161},\\
 \Delta_{w_S}&=\frac{5h(a)}{11}.
\end{split}
 \label{eq:S22}
\end{equation}
Their equality fixes the boundary $a_S$ between the last two cases of Eq.~\eqref{eq:S14} through the relation
\begin{equation}
 1078\ln2+88h((1+u)/2)=1971h(a).
\end{equation}
Since $h(a)$ increases and $h((1+u)/2)$ decreases with $a$ in this range,
the root is unique. We obtain $a_S\approx0.1365$, where the two
equal drops occur at $w_E\approx0.4083$ and $w_S\approx0.4563$.
The height formulas apply locally near this exchange while the
minimizing choices remain unchanged. Thus, changing the initial preparation can
switch the dominant mechanism of entropy reduction from the
elimination of trajectories reaching maximal entanglement
to the trapping of trajectories in product states.

\section{Finite-pulse effects}\label{sec3}

Here, we address finite-pulse effects beyond the ideal click model. They leave the bound $S_{\rm EE}\le h(a)$ above $w_E$ intact, see Sec.~\ref{sec1}, but they can shift the loss of access to maximal entanglement for $a<a_F$ and spread the entropy drops over many small steps. In particular,
we examine the mean entropy tail above $w_2$ [Eq.~(A7)] at $a=0$, including
its terminal-entropy endpoint and its weight in the
weak-measurement limit. We also obtain a stronger bound
for $a<a_F$ which is valid at arbitrary pulse strength. 
We keep the conventions of Sec.~\ref{sec1}, average the
entropy at stopping or at the cutoff of $N_{\rm cyc}$ cycles, and compare
one-sided limits at isolated ties. For $0<\theta=J\delta t<\pi/4$,
factoring the no-click ($\xi=0$) Kraus operator of a kick, see Eq.~(A2) with $\phi=i$, gives the
normalized unitary $\exp(-i\eta\beta A_1A_2/2)$ with 
\begin{equation}\label{beta_def}
\tan(\beta/2)=\tan^2\theta.
\end{equation}
Let us also recall that the
click probability is $\nu=\sin^2(2\theta)/2$.

\emph{Where the mean entropy vanishes.---}We begin with the case $a=0$. For $w>w_2$, consider a
trajectory that has kept $Z$ on qubit~1, so that its state is
$\ket1\ket\chi$, and write $z=\langle\chi|\sigma^z|\chi\rangle$.
By Eq.~\eqref{eq:em-productgap}, qubit~1 switches to a transverse
axis for $w<w_\perp(z)$, which requires $z<0$. A no-click rotation
of qubit~2 toward $\ket1$ can produce such a state. For example,
at $\ket{1+}$ and $w=w_2$, the controller can choose a $(Z,Y)$
kick. The two no-click signs tilt qubit~2 to opposite sides
of the equator. For arbitrarily small tilts, the controller
selects a transverse axis on qubit~1 for $z<0$ and $Z$ for
$z>0$. Thus, an arbitrarily small displacement can resolve an
exact tie of the ideal click model.

To determine whether qubit~2 can change latitude after entering
the southern hemisphere ($z<0$), we compare $Z$ on this qubit with a
transverse Pauli axis $B$ perpendicular to its polarization.
Equation~\eqref{S6} gives
\begin{equation}
 8[g_{(Z,Z)}-g_{(Z,B)}] =z[(1-p)z+2w-2p(1-2w)].
 \label{eq:onset-second}
\end{equation}
For $z>0$, the bracket is positive. Any other transverse
axis with Bloch component $s$ costs $(1-p)s^2/8$ more than $B$.
Thus, starting at the north pole, qubit~2 follows a meridian
in the $XZ$ or $YZ$ plane, turning by $\pm\beta$ without a
click and by $\pm\pi/2$ with a click. 
At the equator, a rotation about $Z$ preserves the latitude. If both transverse components are nonzero, 
only $Z$ minimizes the score on qubit~2. A transverse axis can then be chosen again once it is perpendicular to the polarization.

For $-1<z<0$, the bracket in Eq.~\eqref{eq:onset-second} is positive at $w=w_\perp(z)$,
where it equals $(1+z)[1-p-2p^2/(1-2pz)]$, and increases
with $w$. Thus, for $w>w_\perp(z)$, both qubits keep $Z$.
Subsequent kicks leave $z$ fixed and the state separable.
For 
\[ 
z<z_F=1-2(F^\ast)^2=2a_F-1<0, 
\]
the product test already stops
the run. Thus, entanglement is possible only if the first
southern entry satisfies $z_F\le z<0$ and $w<w_\perp(z)$.

\emph{The last step at a finite cycle cutoff.---}Let $z_{\min}$ be the smallest $z\ge z_F$ reachable at a
first southern entry with at least one cycle left. The set
of such entries is finite and independent of $w$ for $w>w_2$:
all choices before the first southern entry are independent
of $w$ in this range.
Since $w_\perp(z)$ decreases with $z$ and $z_F=2a_F-1$, the
mean entropy vanishes above
\begin{equation}
 w_{\rm edge}=w_\perp(z_{\min})\le w_\perp(z_F)=w_S(a_F),
 \label{eq:onset-edge}
\end{equation}
where we used Eqs.~(S12) and (A12).
If no such entry is possible, the tail is absent.

Just below $w_{\rm edge}$, qubit~1 favors a transverse
axis and qubit~2 still favors $Z$ by the strict inequality
in Eq.~\eqref{eq:onset-second} at the crossing.
For these axes, a kick at $z_{\min}$ entangles the qubits
on a click. Neither qubit is an eigenstate
of its selected Pauli operator, so that the two product terms in
the click state are linearly independent on each qubit.
The overlap of the two conditional states of qubit~2 is
of modulus $|z_{\min}|$. Thus, the entropy immediately
after the click is $h((1+|z_{\min}|)/2)$. It need not equal
$\ln2$. To establish a step in the terminal mean, we must show that
entanglement can survive until the cutoff.

Let us now write $C$ for the matrix of amplitudes in the eigenbases
of the chosen axes. A pure state is entangled precisely when $\det C\ne0$.
Using the phases in Eq.~(A2), a no-click outcome multiplies the diagonal and off-diagonal
amplitudes by $(\cos^2\theta\mp\eta\phi\sin^2\theta)/\sqrt2$,
respectively. Thus, the two unnormalized output matrices $C_\eta$ satisfy
\begin{equation}
 \det C_++\det C_-
 =(\cos^4\theta+\phi^2\sin^4\theta)\det C .
 \label{eq:onset-survival}
\end{equation}
The prefactor is nonzero for both $\phi=1$ and $\phi=i$, with
$\cos 2\theta>0$ for the latter case.
Thus, for every chosen operation, at least one no-click outcome
has nonzero probability and preserves nonzero entanglement. Iteration gives
$\Sbar(w_{\rm edge}^-)>0$. Since the number of histories
is finite and each score is linear in $w$ at a given state,
the mean is piecewise constant. Hence, the tail ends in a finite step.

\emph{Location and weight of the tail.---}We now write $z=-\cos\psi$, so that $\psi$ is the angular distance
of qubit~2 from its south pole. For $w_2<w<w_S(a_F)$,
the contributing entries satisfy $\psi_F\le\psi<\psi_\ast$,
where $\psi_F=2\arccos F^\ast$ and
$w_\perp(-\cos\psi_\ast)=w$. For such weights,
$0<\psi_F<\psi_\ast<\pi/2$.
To locate the last step, let $k$ be the smallest integer
with $k\beta\ge\psi_F$, where $\beta$ has been defined in Eq.~\eqref{beta_def}.  
For $k\beta<\pi/2$ and cycle cutoff $N_{\rm cyc}\ge k+3$, one takes
 $k$ no-click turns in one sense and two quarter turns
in the opposite sense. The first click leaves qubit~2 in
the northern hemisphere and the second gives
$z=-\cos(k\beta)$. Thus, $z_F\le z_{\min}\le-\cos(k\beta)$.
Since $0\le k\beta-\psi_F<\beta$ and $|dw_\perp/dz|\le p^2$
for $z<0$, we obtain
\begin{equation}
 0\le w_S(a_F)-w_{\rm edge}<p^2\beta .
 \label{eq:onset-spacing}
\end{equation}
Thus, even a rare path can determine the position of the
last step. Its height depends on how often such paths occur
and how much entanglement survives.

As $\delta t\to0$ at fixed $\Gamma=J^2\delta t$, we have
$\beta\simeq\nu\simeq2\theta^2$. To bound the tail, let $\vartheta$ be the smallest angular distance
of qubit~2 from the equator or either pole. Until the first
southern entry, quarter turns along a meridian and rotations
about $Z$ on the equator leave $\vartheta$ unchanged. For opposite
no-click turns along a meridian, taking into account
that the two no-click signs for a kick are equiprobable [Eq.~(A2)],
the mean square distance from the original nearest point is 
\[
\frac12\left[(\vartheta+\beta)^2+(\vartheta-\beta)^2\right]=\vartheta^2+\beta^2.
\]
Choosing the nearest point anew can only reduce it. Starting at the north
pole and counting up to the first southern entry or the cycle cutoff bounds the mean square
\begin{equation}\label{variance}
\langle\vartheta^2\rangle\le N_{\rm cyc}(1-\nu)\beta^2.
\end{equation}
Every contributing entry has $\vartheta\ge\min\{\psi_F,\pi/2-\psi_\ast\}$. Since the terminal
entropy is at most $\ln2$, we obtain, for $w_2<w<w_S(a_F)$,
\begin{equation}
 \frac{\Sbar(w)}{\ln2}\le \frac{N_{\rm cyc}(1-\nu)\beta^2}{\min\{\psi_F,\pi/2-\psi_\ast\}^2}.
 \label{eq:onset-weak}
\end{equation}
At fixed observation time $t=N_{\rm cyc}\delta t$, the bound vanishes as $\theta^2$ for every fixed $w>w_2$. 
If $2\Gamma t>\psi_F$, the path constructed above fits within the observation time for sufficiently weak pulses, since $N_{\rm cyc}\beta\to2\Gamma t$. Equation~\eqref{eq:onset-spacing} then shows that $w_{\rm edge}$ approaches $w_S(a_F)>w_2$. The endpoint can therefore stay separated from $w_2$ even as the mean entropy at every fixed $w>w_2$ tends to zero. 
 
\emph{Maximal entanglement above $w_2$.---}The endpoint at $w_{\rm edge}$ in Eq.~\eqref{eq:onset-edge} 
concerns a positive terminal entropy. A separate construction proves that
maximal entanglement is accessible above $w_2$ at finite
pulse strength. For $p=0.1$, $F^\ast=0.99$, $\theta=0.2$,
and $w=0.4504$, a $(Z,Y)$ kick click with $\eta=-1$ takes
$\ket{10}$ to $\ket1\ket+$ with
$\ket+=(\ket0+\ket1)/\sqrt2$. For the same axes and sign,
a no-click outcome gives $\ket1\ket\chi$, where
$\ket\chi=e^{-i\beta Y/2}\ket+$. Both choices minimize
Eq.~\eqref{S6}. Now $z=-\sin\beta$ and
$w_\perp(z)\approx 0.4508>w$, while the right-hand side
of Eq.~\eqref{eq:onset-second} is negative.
Thus, a $(Y,Z)$ kick minimizes the score. Its positive click gives
\begin{equation}
 (\ket0\ket\chi+\ket1 Z\ket\chi)/\sqrt2 .
\end{equation}
Here, $\mathbf r=(z,0,0)$, $\mathbf s=(0,0,z)$,
$T_{xx}=T_{zz}=0$, and $T_{yy}=\cos\beta$. Thus,
$D_y(\mathbf r)=D_y(\mathbf s)\approx -0.1096$ lies
below both competing scores on each qubit. By Eq.~\eqref{eq:S7},
a $Y_1Y_2$ measurement ties the kick. Its positive click
has nonzero probability and produces maximal entanglement.
Neither target passes the stopping test before this click.
After this click, $T_{yy}=1$ and $T_{xx}=T_{zz}=0$, so only $(Y,Y)$ minimizes the score [Eq.~(S2)]. A no-click outcome leaves the state unchanged and a click acts as $Y_2$ up to a phase [Eq.~(A2)], preserving these correlations and maximal entanglement up to the cutoff.
This history demonstrates a maximal-entanglement event
above $w_2$. The location of the last such event requires a separate calculation.

\emph{Stopping bound for nonzero $a$.---}For $0\le a<a_F$, the stopping test gives a stricter bound.
While qubit~1 retains its initial populations, an active
state has probability at most $(F^\ast)^2$ in $\ket{11}$ and hence
at least $1-a-(F^\ast)^2=a_F-a$ in $\ket{10}$. Thus,
$\langle Z_1Z_2\rangle\le 1-2(a_F-a)$. For $w<1/2$,
the signed parity term in the kick-score gap obtained
from Eq.~\eqref{S6} is at most
$p(1-2w)[1-2(a_F-a)]/4$. Using this bound on $T_{zz}$ in the derivation of 
Eq.~(S10), together with Eq.~(A11), gives
\begin{align}
 4[g_{(Z,A_2)}-g_{(X,A_2)}]
 &\le [d+p(2+u)](w_E-w)\notag\\
 &\quad-2p(1-2w)(a_F-a),
 \label{eq:onset-cap}
\end{align}
and likewise for $Y$. The bound is strictly negative at
$w_E$ and hence throughout an interval below it. There,
the controller must retain $Z$ on qubit~1 at every cycle,
so $S_{\rm EE}\le h(a)$ on every trajectory already below
$w_E$. At $a=0$, the bound changes sign precisely at $w_S(a_F)$.
For $a\ge a_F$, the four-consecutive-click history in Sec.~\ref{sec2} gives
$\nu^4(1+u)/128$ as a lower bound on the probability
of terminal maximal entanglement for $N_{\rm cyc}\ge4$,
uniformly for $w_X<w<w_E$. The target passes the stopping
test, so that this lower bound also holds arbitrarily close
to $w_E$ from below.

{\emph{Crossover below $w_2$.---}At $a=0$, the long-time mean entropy of the ideal click model drops from $\ln 2$ to zero at $w_2$ [Eq.~(M10)]. To isolate the effect of no-click motion, consider $w_1<w<w_2$ [Eqs.~(A6) and (A7)] and a first click that prepares $\ket{1+}$, with $\ket{\pm}=(\ket0\pm\ket1)/\sqrt2$. For this illustration,
we resolve ties by choosing the $(X,Z)$ kick as long as it minimizes the score. By Eq.~(A2), successive no-click outcomes give
\begin{equation}
 \cos(m\beta/2)\ket{1+}-i\sin(m\beta/2)\ket{0-}, 
\end{equation}
where $m$ counts the signed turns. Writing $c_m=\cos(m\beta)$, we have $r_z=-c_m$ and $s_x=c_m$, while all other local components and all three diagonal correlations vanish. Equation (S2) then gives 
\begin{equation}
D_z(\mathbf r)-D_x(\mathbf r)=2c_m[x-(1-p)\sin^2(m\beta/2)]
\end{equation}
with $x=w_2-w$.  We now let $L$ be the smallest positive integer for which $(1-p)\sin^2(L\beta/2)\ge x$. We take $L\beta<\pi/2$ and exclude isolated ties at the crossing. Neglecting the cutoff, the probability $u_m$ of a click before $|m|$ reaches $L$ satisfies
\begin{equation}
 u_m=\nu+\frac{1-\nu}{2}(u_{m-1}+u_{m+1}),\quad u_{\pm L}=0. 
\end{equation}
Solving this recurrence at the starting point gives
\begin{equation}
 u_0=1-\frac{1}{\cosh(\kappa L)},\quad \cosh\kappa=\frac{1}{1-\nu}. 
 \end{equation}
For $L=1$, this gives $u_0=\nu$. Next we note that a click at $m$ produces the entropy $h((1+|\sin(m\beta)|)/2)$ by Eq.~(S7). Therefore, counting only clicks before the switch and assigning zero otherwise, the mean (immediate) 
entropy is $u_0[\ln 2+O((L\beta)^2)]$ for $L\beta\ll1$. The terminal mean entropy also depends on the state at the first click, other tied choices, and subsequent evolution on both sides of the switch.
For instance, the positive no-click outcome of the tied $(Y,Z)$ kick gives $T_{yy}=\sin\beta$, which favors $Y$ on qubit 1 to first order in $\beta$ and can postpone the switch.

For $1\ll L$ and $L\beta\ll1$, replacing $L$ by $2\sqrt{x/(1-p)}/\beta$ gives a smooth envelope $u_{\rm env}$. 
With $y=\kappa L$, its logarithmic slope is given by
\begin{equation}
 \frac{d\ln u_{\rm env}}{d\ln x}\simeq\frac{y\tanh y}{2(\cosh y-1)}.
 \label{eq:onset-crossslope}
\end{equation}
This slope decreases from one to zero. Since $\kappa\simeq2\theta$ and $\beta\simeq2\theta^2$, the crossover in this example occurs at $x\sim(1-p)\theta^2/4$.\\

\section{Numerical details}\label{sec4}

We here describe details of the numerical simulations and the associated data analysis.
For each active qubit pair, given the conditioned state $|\Psi(t)\rangle$, we evaluate the predicted cost changes for the next time step for all $6\times6$ possible couplings $K$ using the predictor in Eq.~(A3).  We then draw uniformly from all entries equal to the smallest stored floating-point value, without additional tolerance.
In our finite-pulse simulations, we sample the actual outcomes with their Born probability and propagate the state using Eq.~(M5). The first target check is performed after the first complete cycle. 
Trajectories that reach none of the two target state within fidelity $F^\ast$ (which is 
typically chosen as $F^\ast=0.99$) contribute their final state at the cutoff taken at $N_{\rm cyc}=500$ cycles.
The mean entanglement entropy $\Sbar$ follows by averaging the terminal entropy 
over 5000 trajectory realizations, retaining accepted states, as well as states reaching the cycle cutoff.  
The phase diagram in Fig.~M2 was obtained by applying a piecewise cubic Hermite interpolating polynomial shape-preserving interpolator, using monotonic cubic splines, to the simulated data, returning $\Sbar(w)$ for given $a$ on a grid of 500 evenly spaced values of $w\in[0,1]$. The data for the simulated grid points $(w,a)$ can be found in the Zenodo dataset \cite{Zenodo}.

For estimating the ridge $\wcrit(a)$ at fixed $a$ from simulation data, 
the gradient $|\partial_w\Sbar(w,a)|$ has been numerically evaluated on a coarse-grained set of $w$ values.
For $a>0.1$, the distance between points on the $w$-grid was 
increased to avoid artificial amplification effects due to overly small step sizes. 
At fixed $a$, we locate $\wcrit$ at the peak of the data $D_i=|(\partial_w\overline{S}_{\mathrm{EE}})_i|$ on the coarsened simulation grid. 
For the fits in Fig.~\ref{figS3} (see below) to the data of Fig.~M3, the ranges in $w$
for $a=0$, $0.01$, $0.02$, $0.04$, and $0.06$ are given by $0.375$--$0.449$, $0.350$--$0.430$, $0.350$--$0.448$, $0.350$--$0.410$, and $0.325$--$0.410$, respectively. For the fits in the inset of Fig.~M4, they are $0.410$--$0.490$ for $N=2$, and $0.430$--$0.500$ for $N>2$.

Next, we briefly comment on numerical simulations for $N>2$. In Fig.~M4, the initial state and targets are
\begin{align} \label{eq:largertargets}
\begin{split}
 \ket{\Psi(0)}&=\ket{0\dots0}, \quad
 \ket{\Psi_f^{(1)}} =\frac{\ket{0\dots0}+\ket{1\dots1}}{\sqrt2},\\
 \ket{\Psi_f^{(2)}}&=\ket{\mathrm{GHZ}_{N-1}}\otimes\ket0,
\end{split}
\end{align}
where $\ket{\mathrm{GHZ}_N}=\ket{\Psi_f^{(1)}}$ and $\ket{\mathrm{GHZ}_1}=\ket{+}$. 
The single-target costs include all proper-subsystem reduced-state distances and a global fidelity term, 
see Eqs.~(37)--(40) in Ref.~\cite{Morales2024}. The subsystem weights 
defined in Ref.~\cite{Morales2024} were chosen as $p_r=9\times 10^{-r}$ for $r<N$, and $p_N=10^{-(N-1)}$. Each cycle pairs adjacent qubits from a randomly chosen starting position on a periodic chain, where the pairs are disjoint and one qubit is idle for odd $N$. All couplings are chosen from the state at the beginning of the cycle. After the pair outcomes, the controller is refreshed and the stopping test is applied. The cost updates use the predictor in Ref.~\cite{Morales2024}.

\section{Entropy thresholds}\label{sec5}

\begin{figure*}
\centering
\includegraphics[width=\linewidth]{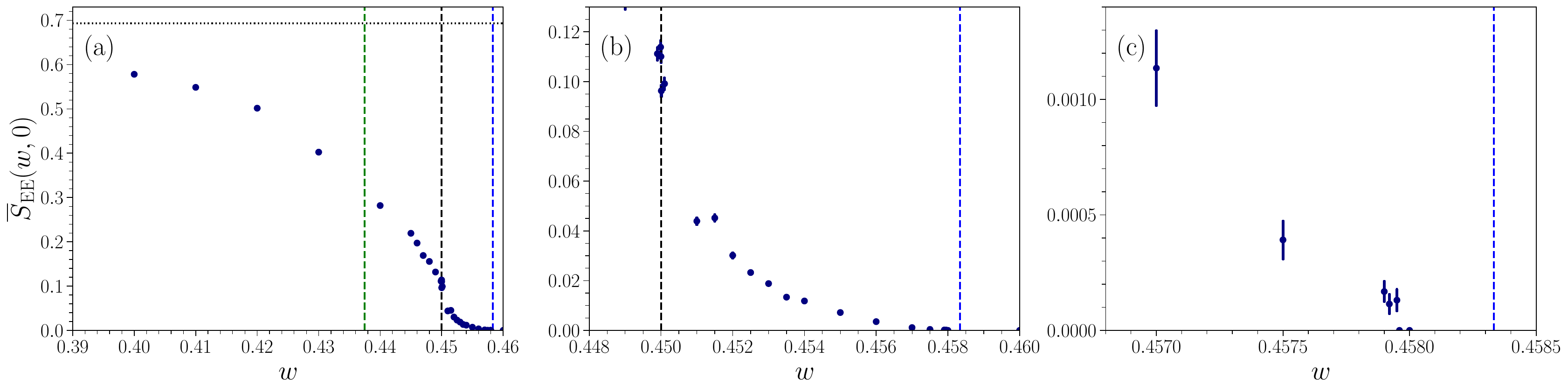}
\caption{Mean entanglement entropy $\Sbar(w,0)$ vs $w$ at $a=0$ for the
parameters of Fig.~M2, on three successively narrower ranges of $w$.
The green, black, and blue dashed lines mark the switching weights
$w_1=7/16$ [Eq.~(A6)], $w_2=w_0(0)=9/20$ [Eq.~(A7)], and
$w_E(0)=w_S(0)=11/24$ [Eqs.~(M12) and (A12)], respectively, and the
dotted line marks $\ln2$. Data points are simulation results taken from Fig.~M3. 
(a)~Below $w_2$, the mean entropy decreases
gradually instead of jumping from $\ln2$ to zero as in the ideal click
model. (b)~Above $w_2$, a tail of small entropy persists. (c)~The tail
ends just below $w_E(0)$, because the stopping test ends the runs that
come too close to the product target, see Sec.~\ref{sec1}. Error bars give one
standard error of the mean.}
\label{figS1}
\end{figure*}

\begin{figure*}
\centering
\includegraphics[width=\linewidth]{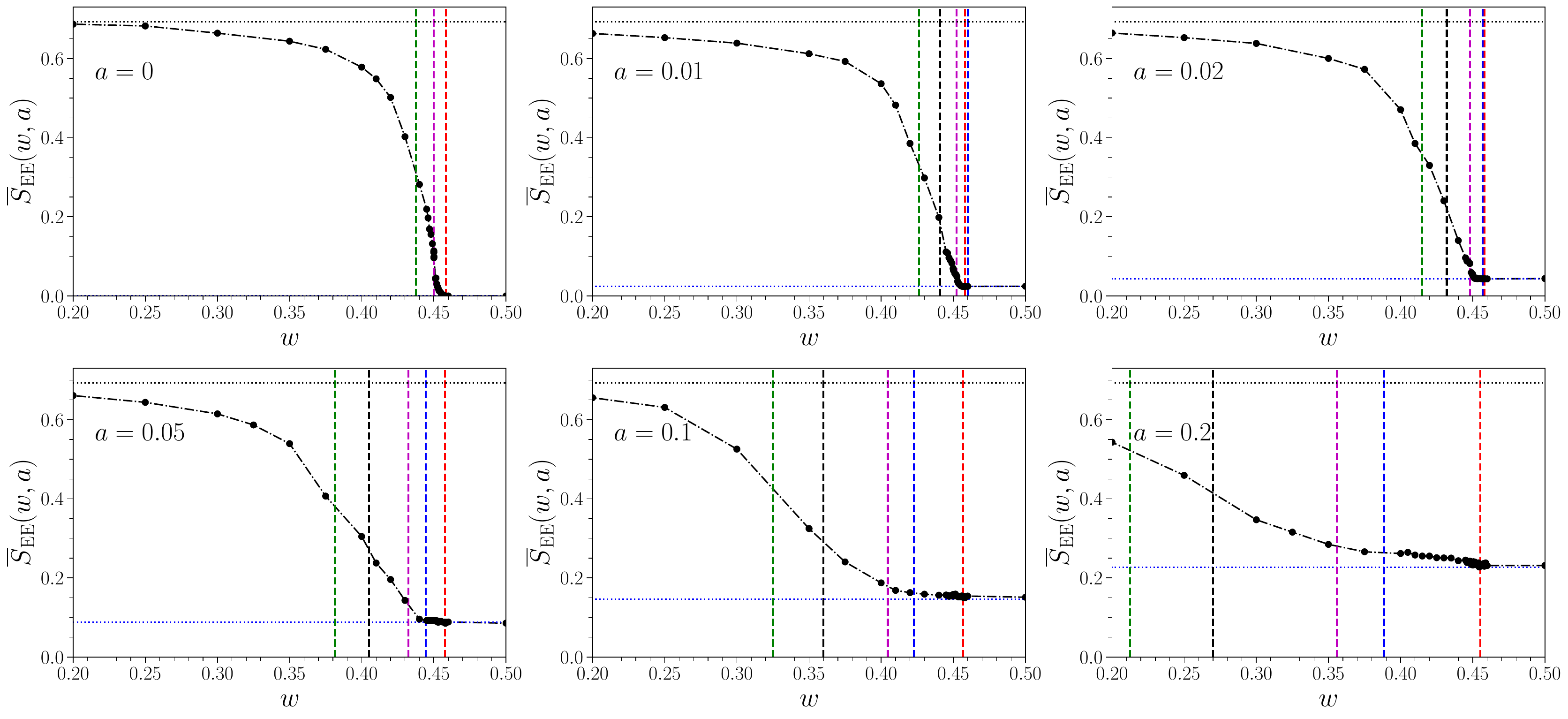}
\caption{Mean entropy $\Sbar(w,a)$ vs $w$ at fixed $a$
for the parameters of Fig.~M2. Data points show simulation results obtained from the protocol used 
for Fig.~M3. The vertical dashed lines mark the
switching weights of the ideal click model: $w_1(a)$ [green,
Eq.~(A8)], $w_0(a)$ [black, Eq.~(M11)], $w_X(a)$ [magenta, Eq.~(A9)],
$w_E(a)$ [blue, Eq.~(M12)], and $w_S(a)$ [red, Eq.~(A12)]. At $a=0$,
the black and magenta lines coincide at $w_2=9/20$, and the blue and
red ones at $11/24$. The black dotted line marks $\ln2$, and the blue
dotted line the large-$w$ baseline $S_{\rm low}(a)$ of Eq.~(M2).
Dash-dotted curves connecting the data points are guides to the eye.}
\label{figS2}
\end{figure*}

In Secs.~\ref{sec1}--\ref{sec3}, we located the weights at which the minimizing operation switches for specific classes of states, and we computed or bounded the resulting entropy jumps. In the ideal click model, the mean entropy is piecewise constant in $w$, with steps only at such weights. At finite pulse strength, the crossings at a given state remain the same, but no-click outcomes displace the states and lift ties. This alters the probabilities of the routes and hence the heights of the steps (End Matter). The main text characterizes the transition by two weights only, the ridge $\wcrit(a)\approx w_0(a)$ and $w_c(a)\approx w_E(a)$. Here, we compare all thresholds with the simulated mean entropy at the parameters of Fig.~M2. This comparison shows which feature of $\Sbar(w,a)$ each threshold controls and which predictions of the ideal click model persist at finite pulse strength. We also specify how the ridge, its width, the baseline $S_{\rm low}(a)$, and the parameters in Eq.~(M2) are obtained from the data.

\emph{Ridge, baseline, and fits.---}At fixed $a$, let $D_i$ be the numerical estimate of $|\partial_w\Sbar|$ at the grid point $w_i$. The ridge $\wcrit(a)$ is located at the maximum $D_{\max}$ of $D_i$. Moving outward from the ridge, let $w_L$ and $w_R$ be the first grid points on either side at which $D_i\le D_{\max}/4$. We define the full ridge width as $w_R-w_L$. In Fig.~M2, this width is shown as a horizontal bar at each $a$. The baseline $S_{\rm low}(a)$ in Eq.~(M2) is the equally weighted mean of $\Sbar$ at the four largest simulated weights below $w=1$. To account for the numerical uncertainty of $\wcrit$ while remaining close to the ridge, we fit within the window $10^{-3}\le\wcrit-w\le10^{-1}$. At fixed $\wcrit$ and $S_{\rm low}$, we minimize
\begin{equation}
 \chi^2=\sum_i\frac{[\DeltS_i-B(\wcrit-w_i)^\alpha]^2}{s_i^2}
 \label{eq:fit}
\end{equation}
with respect to $B$ and $\alpha$, where $s_i$ is the standard error of the trajectory mean at $w_i$. The error bars on $\alpha$ and $B$ are formal fit errors conditional on the ridge, the baseline, and the window.

\emph{Mean entropy at $a=0$.---}Figure~\ref{figS1} shows $\Sbar(w)$ at $a=0$ together with $w_1=7/16$, $w_2=9/20$, and $w_E(0)=w_S(0)=11/24$ [Eqs.~(A6), (A7), (M12), and (A12)]. In the ideal click model, the long-time mean drops from $\ln2$ to zero at $w_2$ [Eq.~(M10)], whereas $w_1$ only separates maximal entanglement on the first click from that on the second click. At finite pulse strength, $\Sbar$ decreases gradually as $w$ approaches $w_2$. For $w_1<w<w_2$, the example at the end of Sec.~\ref{sec3} identifies one cause: no-click outcomes after the first click can switch qubit~1 to $Z$ before an entangling click. In this example, the crossover occurs at $w_2-w\sim(1-p)\theta^2/4$. For $\theta=0.2$, this scale is comparable to $w_2-w_1=1/80$.

Figures~\ref{figS1}(b) and \ref{figS1}(c) resolve the residual tail above $w_2$. On trajectories that have kept $Z$ on qubit~1, no-click rotations can move qubit~2 into the southern hemisphere, where a transverse axis on qubit~1 can still win above $w_2$, see Sec.~\ref{sec3}. At the finite cycle cutoff, the mean is piecewise constant in $w$, and the tail ends in a finite step at $w_{\rm edge}$ [Eq.~\eqref{eq:onset-edge}]. For the present parameters, $w_{\rm edge}$ lies below $w_S(a_F)$ by less than $p^2\beta$ [Eq.~\eqref{eq:onset-spacing}]. Since $w_S(a)$ decreases with $a$, $w_S(a_F)$ lies slightly below the guide at $w_S(0)=11/24$ in Fig.~\ref{figS1}(c). At every fixed $w>w_2$, the mean entropy vanishes in the weak-measurement limit at fixed observation time [Eq.~\eqref{eq:onset-weak}], whereas the endpoint approaches $w_S(a_F)$ for $2\Gamma t>\psi_F$.

\emph{Preparations with $a>0$.---}Figure~\ref{figS2} shows $\Sbar(w,a)$ at several $a$ together with $w_1(a)$, $w_0(a)$, $w_X(a)$, $w_E(a)$, and $w_S(a)$ [Eqs.~(A8), (M11), (A9), (M12), and (A12)]. At $a=0$, $w_0=w_X=w_2$ and $w_E=w_S$, so that the corresponding guides coincide.
In the ideal click model, for $w>w_1(a)$, the first click keeps $Z$ on qubit~1 and produces the entropy $h(a)$. Three of its four equally probable outcomes lose their two-click route to maximal entanglement at $w_0(a)$, and the fourth loses it at $w_X(a)$. Where the decrease of $\Sbar$ is steep, it lies near $w_0(a)$, in line with the ridge in Fig.~M2. Above $w_E(a)$, no state with the populations of qubit~1 favors a transverse axis, and the bound $S_{\rm EE}\le h(a)$ [Eq.~(A4)] holds on every trajectory at any pulse strength [Eq.~\eqref{eq:em-allpulses}]. For $a<a_F$, Eq.~\eqref{eq:onset-cap} extends this bound to an interval below $w_E(a)$, and the last route to maximal entanglement closes at $w_X(a)$ in the ideal click model. For $a\ge a_F$, this route remains open up to $w_E(a)$ at arbitrary pulse strength, see Sec.~\ref{sec3}.

\begin{figure}
\centering
\includegraphics[width=\linewidth]{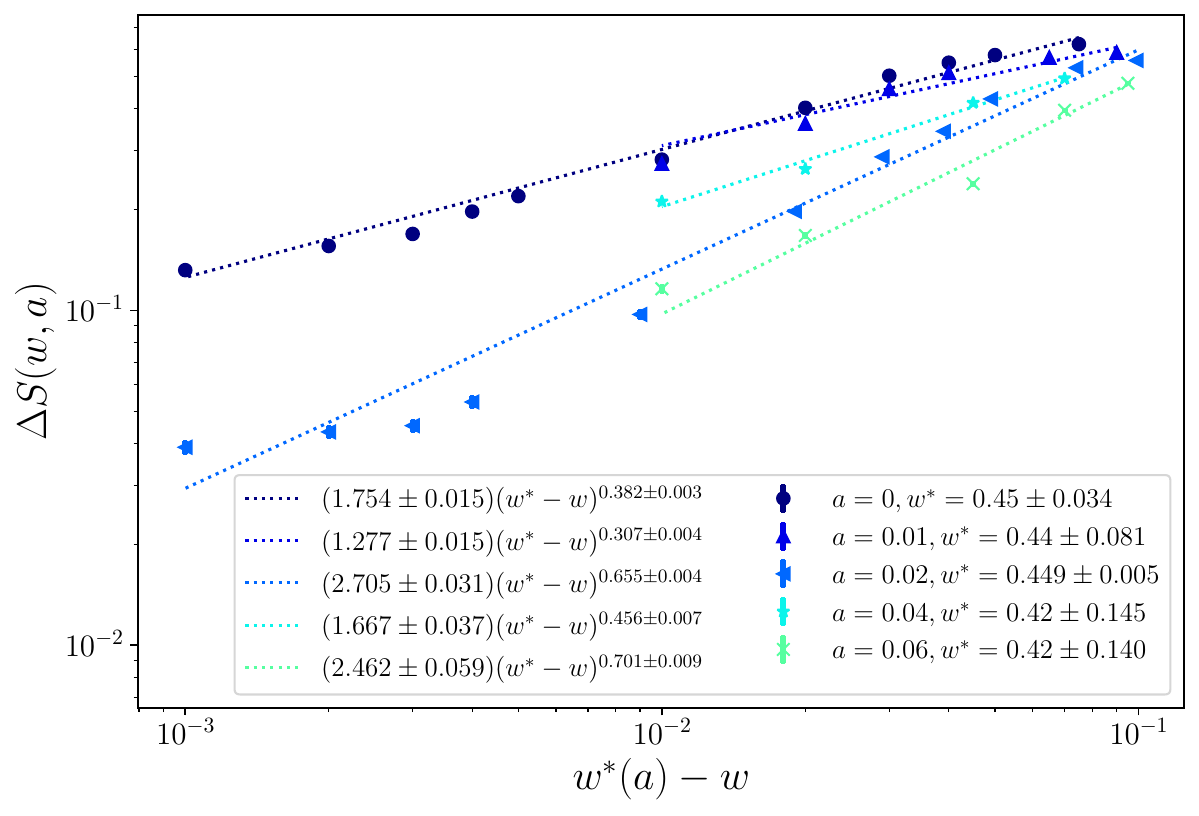}
\caption{Fits of the data in Fig.~M3 for $\Delta S$ vs $\wcrit(a)-w$ below the ridge, $w<\wcrit(a)$, to Eq.~(M2), using double-logarithmic scales for various $a$.  The parameters are $J=1$, $\delta t=0.2$, $p=0.1$, and $F^\ast=0.99$, 
with the initial state (M8) and the targets in Eq.~(M9). The legend shows the corresponding effective exponent $\alpha(a)$ and the prefactor $B(a)$.}
\label{figS3}
\end{figure}
\begin{figure}
\centering
\includegraphics[width=\linewidth]{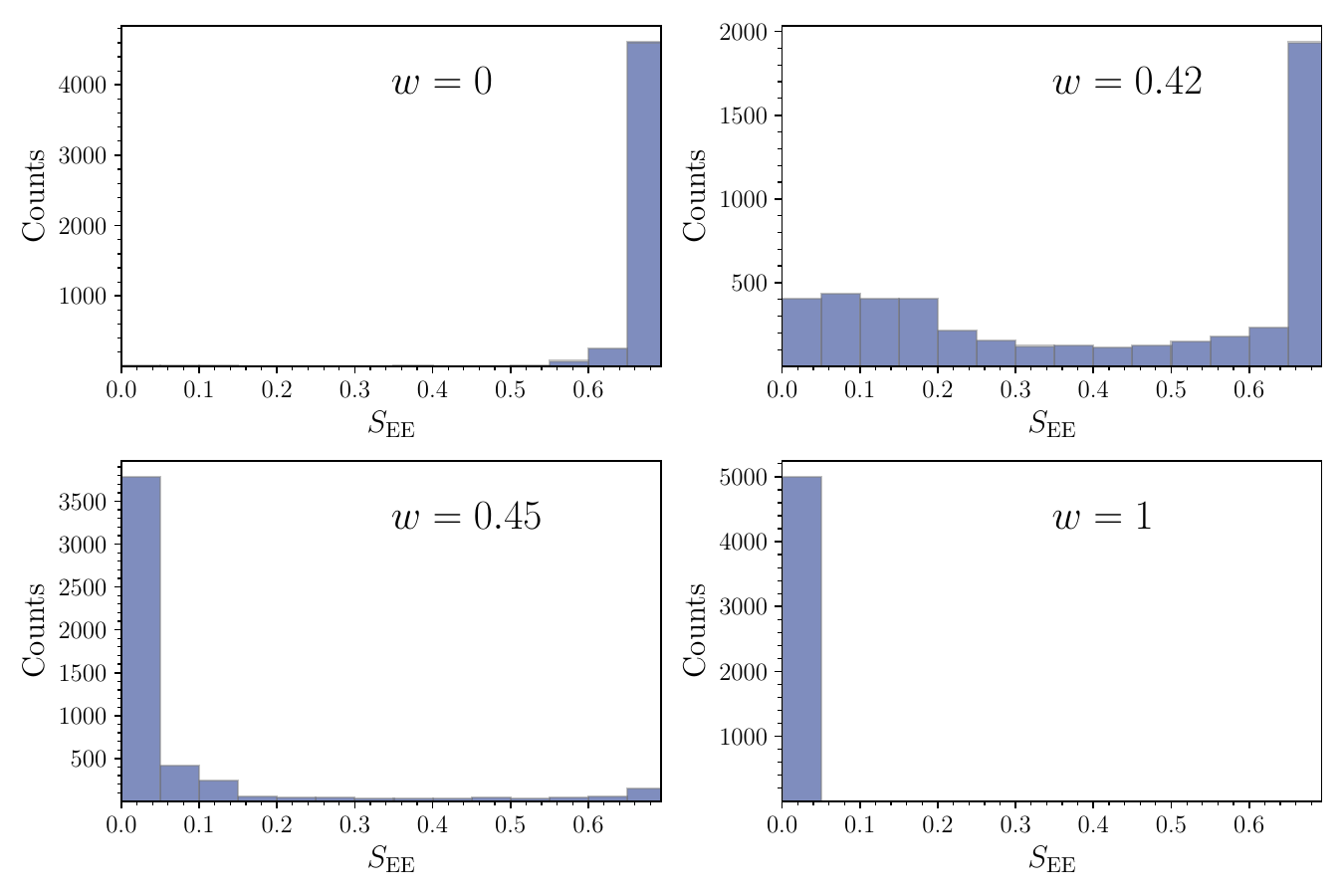}
\caption{Entanglement entropy ($\SEE$) distributions, where different panels are for different weights $w$. 
The histograms show the number of entropy counts falling into the respective entropy window. Here, we studied the two-qubit case in Figs.~M2 and M3, using Eq.~(M8) with
$a=0.0075$, the target states (M9), $J=1$, $\delta t=0.2$, $p=0.1$, and $F^\ast=0.99$.}
\label{figS4}
\end{figure}

Equation~\eqref{eq:S14} ranks the drops of the ideal click model by their long-time heights. For $a$ near $a_S$, the mean between $w_E(a)$ and $w_S(a)$ equals $h(a)$ and drops to $6h(a)/11$ at $w_S(a)$, where product states with qubit~2 at its south pole become trapped, see Sec.~\ref{sec2}. At finite pulse strength, these heights and their ranking need not carry over, because no-click outcomes change the probabilities of the routes. In Fig.~\ref{figS2}, $\Sbar$ lies well below $h(a)$ between $w_E(a)$ and $w_S(a)$, and only a weak decrease remains near $w_S(a)$. This is the behavior anticipated in the End Matter: finite pulses leave the crossings at given states unchanged but alter the heights of the drops.

\begin{figure*}
\centering
\includegraphics[width=0.85\linewidth]{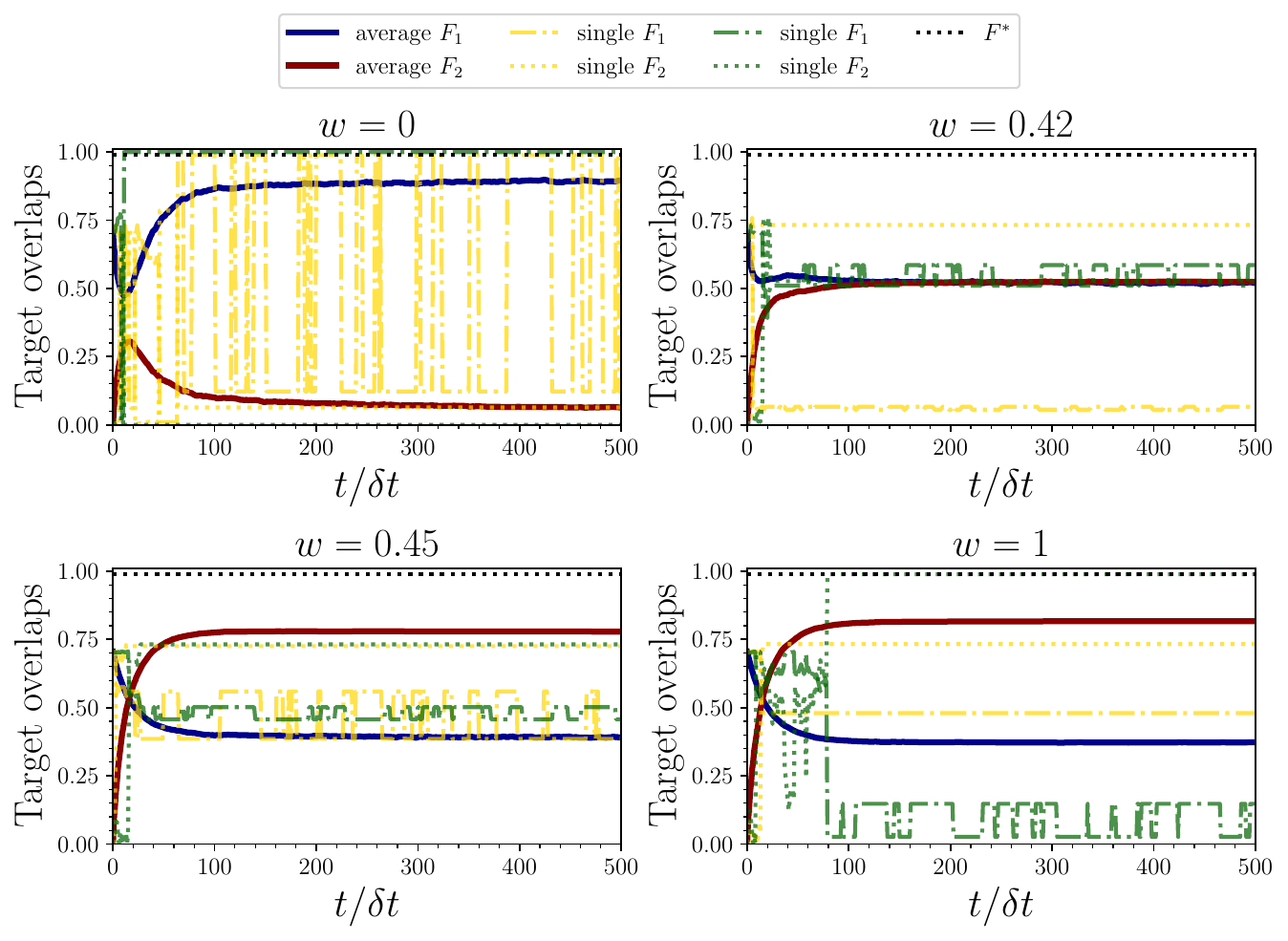}
\caption{Target overlaps $F_j(t)=|\langle\Psi_f^{(j)}|\Psi(t)\rangle|$ for the four weights and parameters of Fig.~\ref{figS4}. The dash-dotted and dotted curves show individual trajectories for the Bell target ($F_1$) and the product target ($F_2$), respectively. Solid blue and red curves give the respective averages over all 5000 trajectories. The horizontal black line marks $F^*=0.99$; time is in units of $\delta t$. }
\label{figS5}
\end{figure*}

The blue dotted horizontal lines in Fig.~\ref{figS2} mark $S_{\rm low}(a)$. Residual entropy above $w_E(a)$ can arise in two ways. For $a<a_F$, the product test accepts states such as $\ket{E_\pm}$ [Eq.~(A10)], whose overlap $\sqrt{1-a}$ with $\ket{11}$ exceeds $F^\ast$, although their entropy is $h(a)$. For $a\ge a_F$, these states pass neither test, and their entropy is conserved above $w_E(a)$, see Sec.~\ref{sec2}. Such runs reach the cycle cutoff and retain $h(a)$.

\emph{Fits to Eq.~(M2).---}Figure~\ref{figS3} shows $\DeltS$ versus $\wcrit(a)-w$ for several $a$ on double-logarithmic scales, together with the fits obtained from Eq.~\eqref{eq:fit}. 
The legend shows the resulting $\alpha(a)$ and $B(a)$. 
To see what the fitted exponent measures, let $x_i=\wcrit-w_i$ be ordered by decreasing value, and assume $\DeltS_i>0$ in the window. A least-squares fit of $\ln\DeltS$ against $\ln x$ with positive coefficients $W_i$ gives
\begin{equation}
 \alpha=\sum_i\omega_i
 \frac{\ln\DeltS_i-\ln\DeltS_{i+1}}{\ln x_i-\ln x_{i+1}},
 \label{eq:alpha-slopes}
\end{equation}
where
\begin{equation}
 \omega_i=\frac{(\ln x_i-\ln x_{i+1})\sum_{j\le i}W_j(\ln x_j-\overline{\ln x})}{\sum_jW_j(\ln x_j-\overline{\ln x})^2}
\end{equation}
and the overbar denotes the mean with coefficients $W_j$. Since $\ln x_j$ decreases with $j$, the partial sums are nonnegative, and the $\omega_i$ sum to one. At the minimum of Eq.~\eqref{eq:fit}, the conditions for $B$ and $\alpha$ coincide with those of the logarithmic fit with
\begin{equation}
 W_i=\frac{x_i^{2\alpha}}{s_i^2}\,\frac{r_i-1}{\ln r_i},\quad r_i=\frac{\DeltS_i}{Bx_i^\alpha},
\end{equation}
where the second factor equals one at $r_i=1$. Thus, $\alpha$ is a weighted average of the logarithmic slopes between successive data points in the window. At a finite cycle cutoff, the mean is piecewise constant in $w$, see Sec.~\ref{sec3}, so that each slope reflects the steps between two grid points, and $\alpha$ characterizes their envelope over the window.

At $a=0$, the example at the end of Sec.~\ref{sec3} shows how the slopes vary. For $w_1<w<w_2$, the smooth approximation $u_{\rm env}$ to the probability of an entangling click before the switch has a logarithmic slope that decreases from one to zero as $w_2-w$ increases through $(1-p)\theta^2/4$ [Eq.~\eqref{eq:onset-crossslope}]. With $\wcrit(0)\approx w_2$, the window also includes weights below $w_1$, and other tied choices contribute, see Sec.~\ref{sec3}. The fitted $\alpha(0)$ therefore averages slopes from different regimes and depends on the window.

\section{Histograms and trajectories}\label{sec6}

In this section, we present histograms and individual measurement-resolved trajectories obtained from numerical simulations. We focus on the two-qubit example presented in the main text, see Figs.~M2 and M3 and Eqs.~(M8) and (M9). First, in Fig.~\ref{figS4}, we show histograms for the distribution of the terminal entanglement entropy ($\SEE$). We consider the initial state in Eq.~(M8) with $a=0.0075$, where different panels show results for different $w$. For $w\ll\wcrit\approx 0.45$, the entropy distribution is peaked at the maximal value $\ln 2$. However, as one approaches the ridge, a broadened distribution develops where low-entropy states cause a second peak near $S_{\rm EE}=0$. Well above the ridge, only this peak is observed.  While these histograms appear consistent with Eq.~(M2), the detailed threshold behavior of $\Sbar(w,a)$ discussed in Sec.~\ref{sec5} is not resolved by them.  

Next, for the same two-qubit example, Fig.~\ref{figS5} illustrates that the transition occurs over a finite observation time by showing representative individual trajectories (i) for $w=0$, (ii) for $w=0.42$, i.e., slightly below the ridge, (iii) for $w=0.45$, and (iv) for $w=1$. In each panel, we depict $F_j(t)=|\langle\Psi_f^{(j=1,2)}|\Psi(t)\rangle|$ for both target fidelities, using a few individual trajectories as well as averages over all 5000 trajectories.  
The traces show how the dynamics changes with $w$ within the observation time. In the ideal click model, a finite-time jump follows directly from histories with exactly two clicks, see Sec.~\ref{sec1}.
To see this, we consider the 
case $a=0$ with $w_1<w<w_2$ and $p<1/3$, using $w_1=(1-3p)/(2-4p)$ [Eq.~(A6)] and $w_2=(1-p)/2$ [Eq.~(A7)].
In that case, trajectories with exactly two clicks already give positive mean entropy at every positive time, while for $w>w_2$, the mean entropy vanishes. 
Thus, the transition at $w=w_2$ requires only a finite observation time.  
Finite pulses beyond the ideal click limit explore additional states and can change the mean entropy drops, see Sec.~\ref{sec5}, but the transition persists and remains at finite observation time.  

\begin{figure}
\centering
\includegraphics[width=\linewidth]{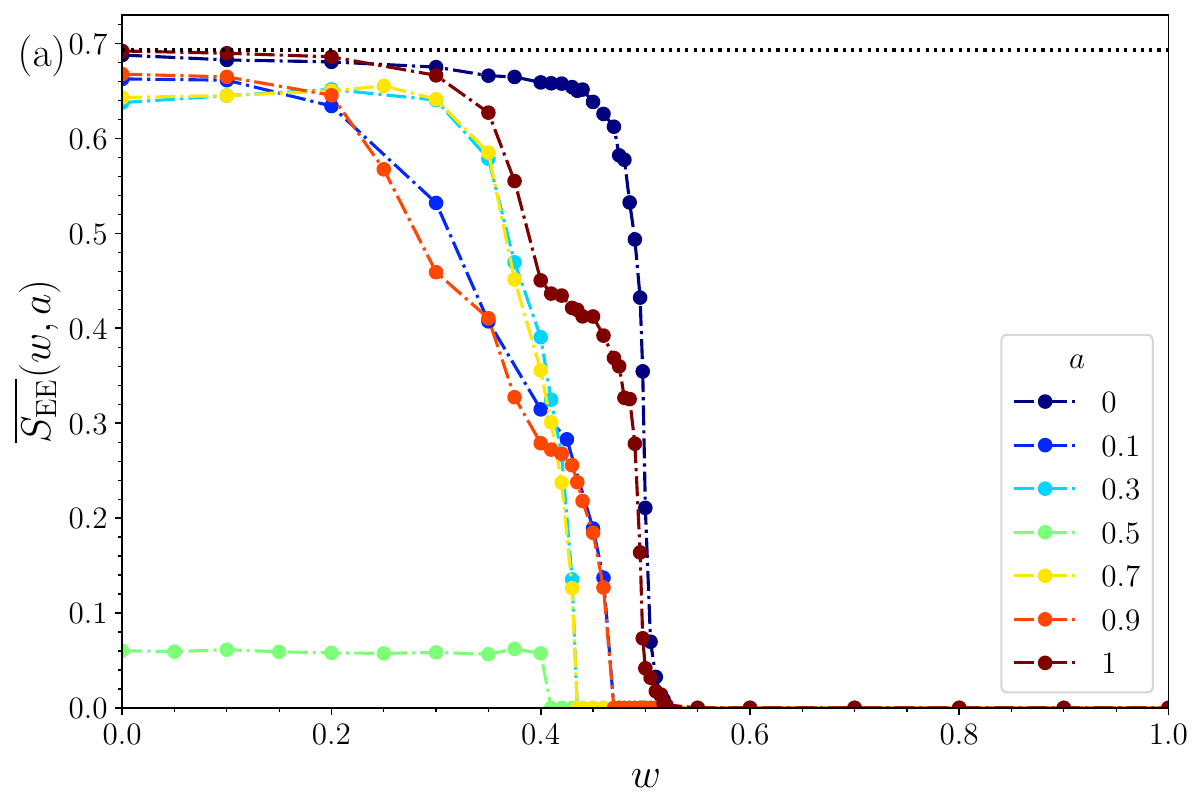}
\includegraphics[width=\linewidth]{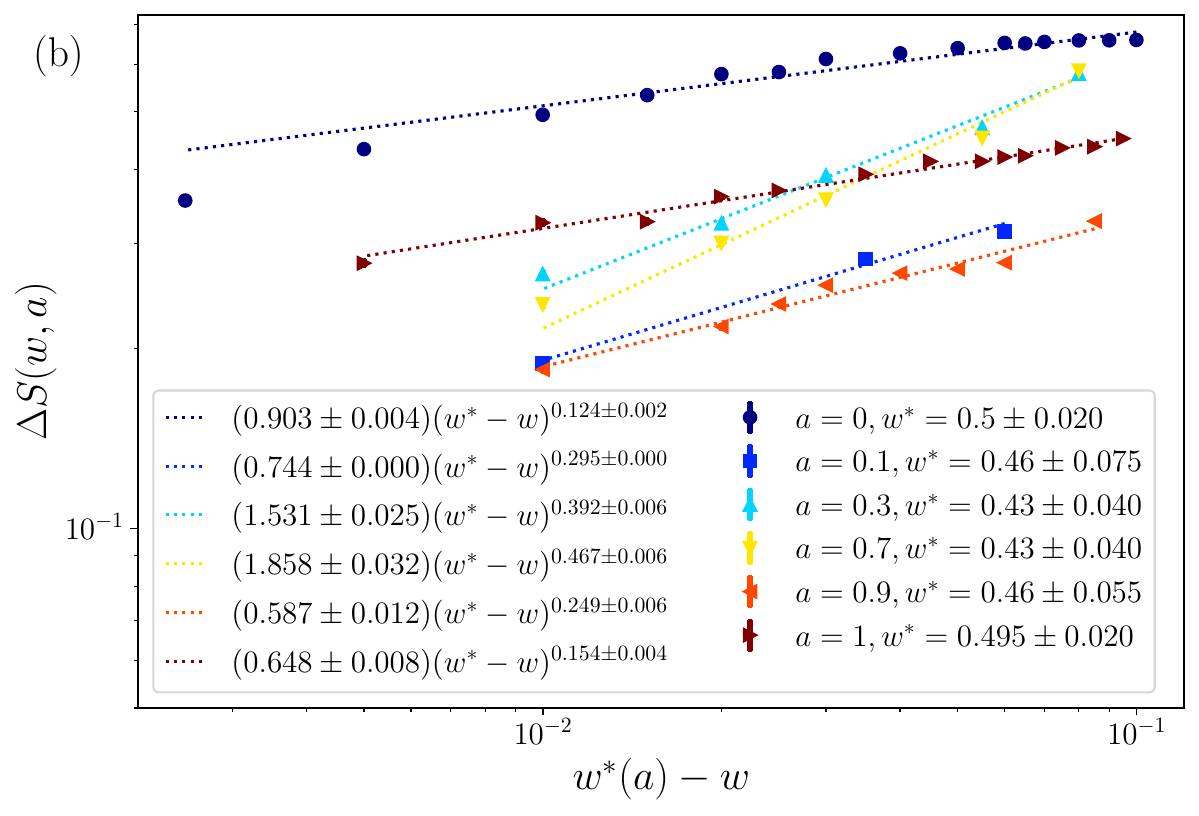}
\caption{$\Sbar(w,a)$ for two qubits with the non-orthogonal targets \eqref{eq:targ}, using the initial states in Eq.~(M8), $J=1$, $\delta t=0.2$, $p=0.1$, and $F^\ast=0.99$. 
(a) $\Sbar(w,a)$ vs $w$ for different $a$. The size of each data point is of the order of the standard deviation of the respective ensemble average. 
Dash-dotted curves are guides to the eye only; the dotted horizontal line gives $\ln 2$.
(b) $\Delta S(w,a)$ vs $\wcrit(a)-w$ for several $a$ on a
double-logarithmic scale. The values for $\alpha$ and $B$ are obtained from fits to Eq.~(M2).} 
\label{figS6}
\end{figure}

\begin{figure}
\centering
\includegraphics[width=\linewidth]{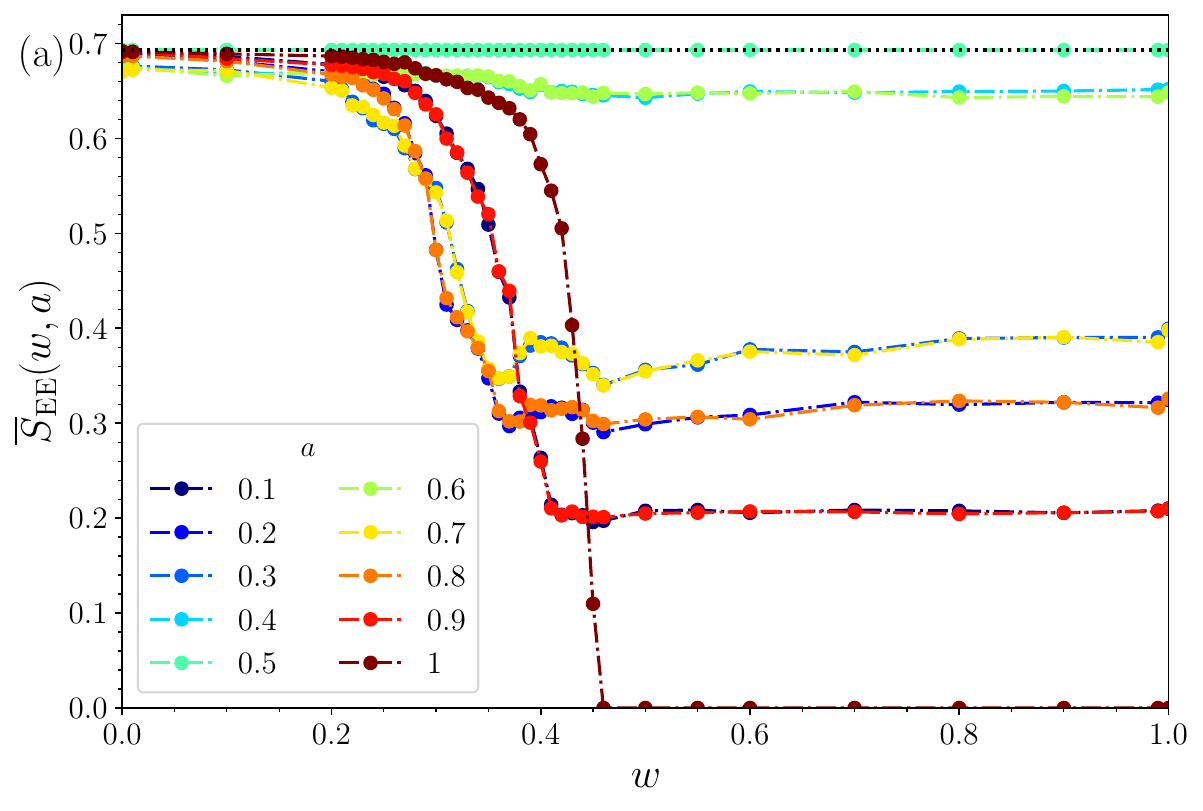}
\includegraphics[width=\linewidth]{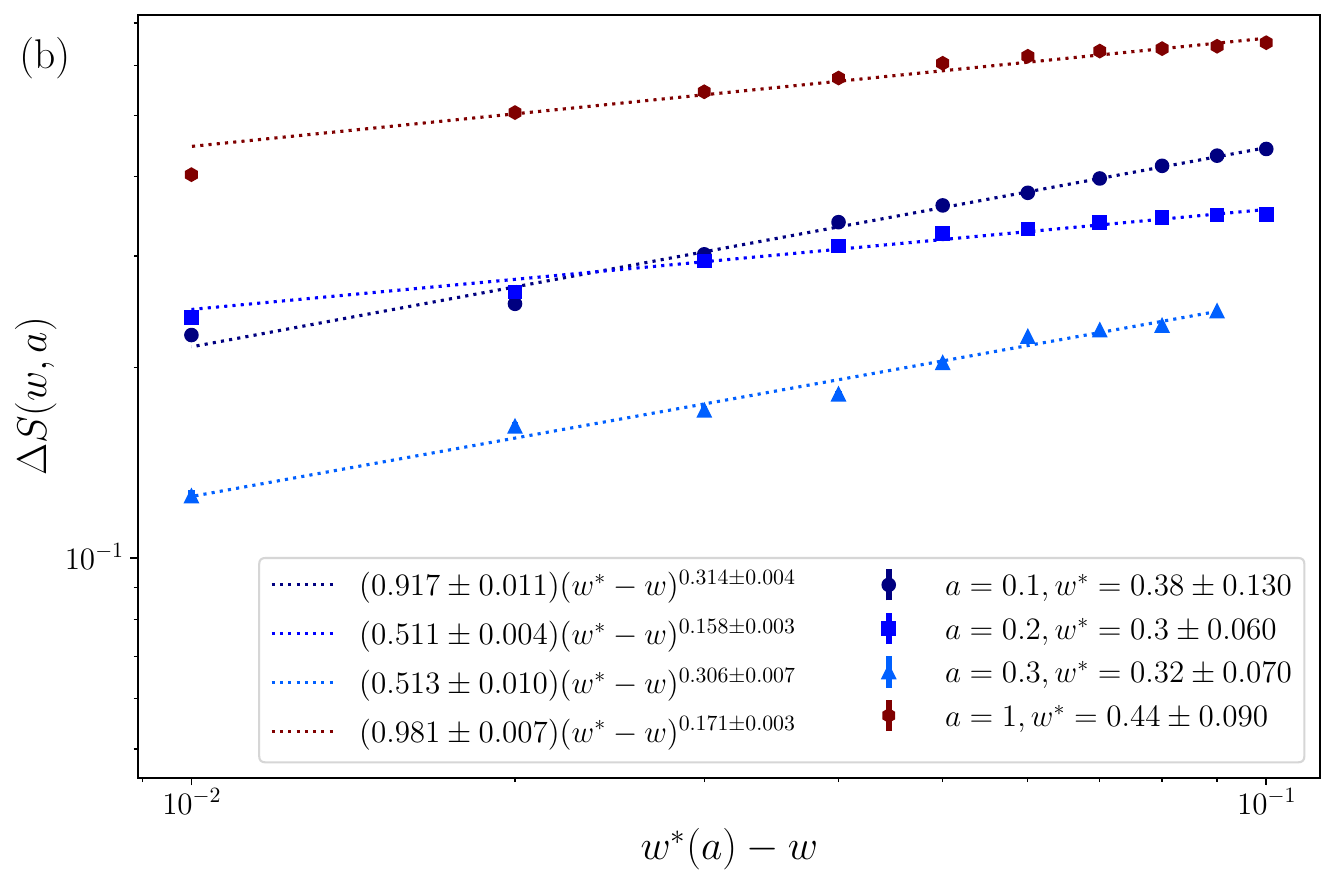}
\caption{$\Sbar(w,a)$ for two qubits using the entangled initial states \eqref{eq:init} and the targets~(M9). All other parameters are as in Fig.~\ref{figS6}.  (a) $\Sbar(w,a)$ vs $w$ for different $a$. 
(b) $\Delta S(w,a)$ vs  $\wcrit(a)-w$ for several $a$ on a
double-logarithmic scale; $\alpha$ and $B$ are obtained from fits to Eq.~(M2).} 
\label{figS7}
\end{figure}

\section{Non-orthogonal target states}\label{sec7}

Here, we provide numerical simulation data for another example showing
an entanglement transition in the two-qubit case. 
As initial-state family, we again consider Eq.~(M8). However, as competing targets we choose the non-orthogonal states 
\begin{equation}\label{eq:targ}
 |\Psi_f^{(1)}\rangle= |\Phi_{0,+}\rangle,\qquad |\Psi_f^{(2)}\rangle= |+ 0\rangle,
\end{equation}
with the Bell state $|\Phi_{0,+}\rangle$ defined as in Eq.~(M4) and the single-qubit states
$|\pm \rangle=\frac{1}{\sqrt2}(|0\rangle \pm |1\rangle).$
Note that for the case discussed in the main text, see Figs.~M2 and M3 and Eq.~(M9), the target states are orthogonal.
Numerical results for $\Sbar(w,a)$ vs $w$ for different values of $a$ are shown in Fig.~\ref{figS6}(a). 
For $a=1$, this example coincides with the $N=2$ case in Fig.~M4.
From Fig.~\ref{figS6}(b),
we observe a power-law-like onset of the excess entropy for $w<\wcrit(a)$ fitted by Eq.~(M2).  Here,
the large-$w$ phase is characterized by $S_{\rm low}=0$. 

For the targets \eqref{eq:targ}, the large-$w$ behavior follows from the axis on qubit 2. At 
$\ket{\chi}\ket0$, with $r_k=\langle\chi|\sigma_k|\chi\rangle$, the kick scores for fixed first axis $i$ and $B=X,Y$ obey
\[
 8(g_{iZ}-g_{iB})=1-p-2w-2p[(1-w)r_z+wr_x]\leq 1+p-2w.
\]
Thus, $w>(1+p)/2$ suffices to keep $Z$ on qubit 2. For a tied measurement, the click sign is deterministic, see Eq.~\eqref{eq:S7}. Every outcome leaves qubit 2 in $\ket0$, so that the entropy stays zero at any pulse strength for large $w$, as observed in Fig.~\ref{figS6}.

In contrast to this behavior, one finds from Fig.~M3 that $S_{\rm low}(a)>0$ for $a>0$ in that example, since then qubit 2 must be turned toward $\ket1$. With $Z$ as the first axis, this turn depends on the state of qubit 1. As a consequence, state trajectories not reaching the product target at the cycle cutoff can still retain entanglement, resulting in $\Sbar>0$.

\begin{figure}
\centering
\includegraphics[width=\linewidth]{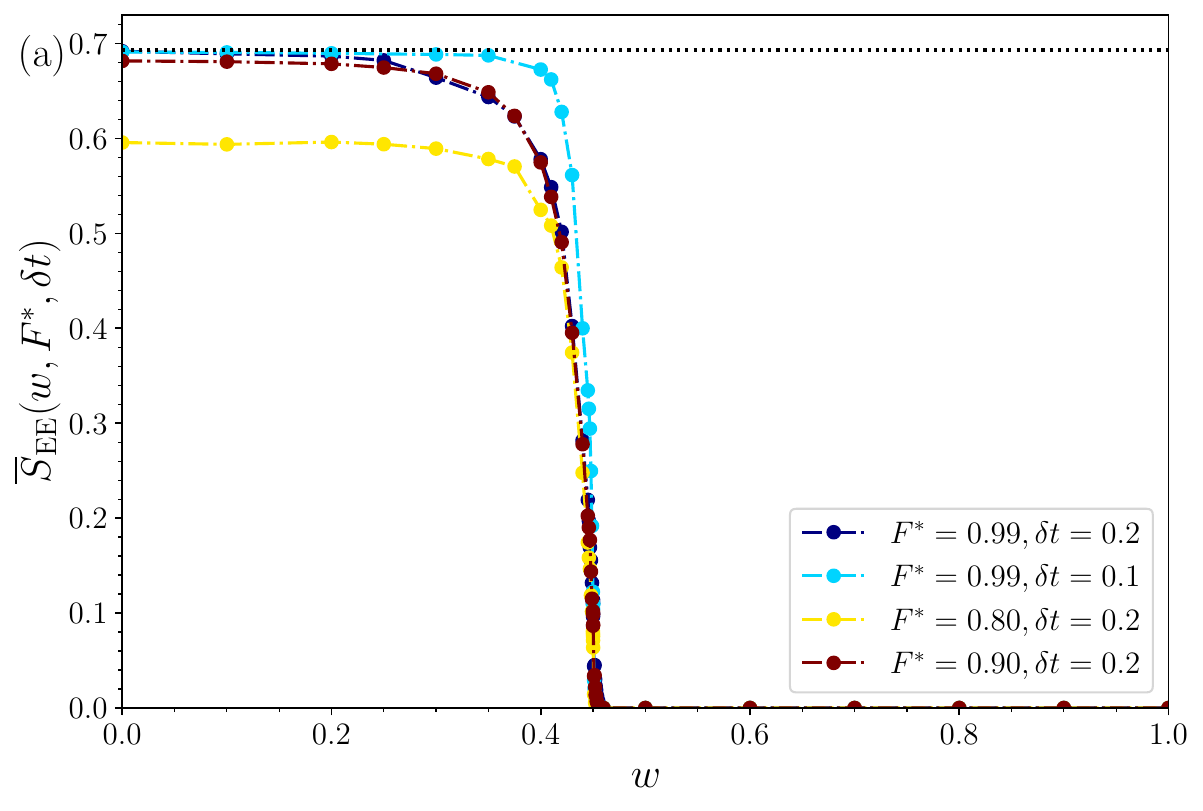}
\includegraphics[width=\linewidth]{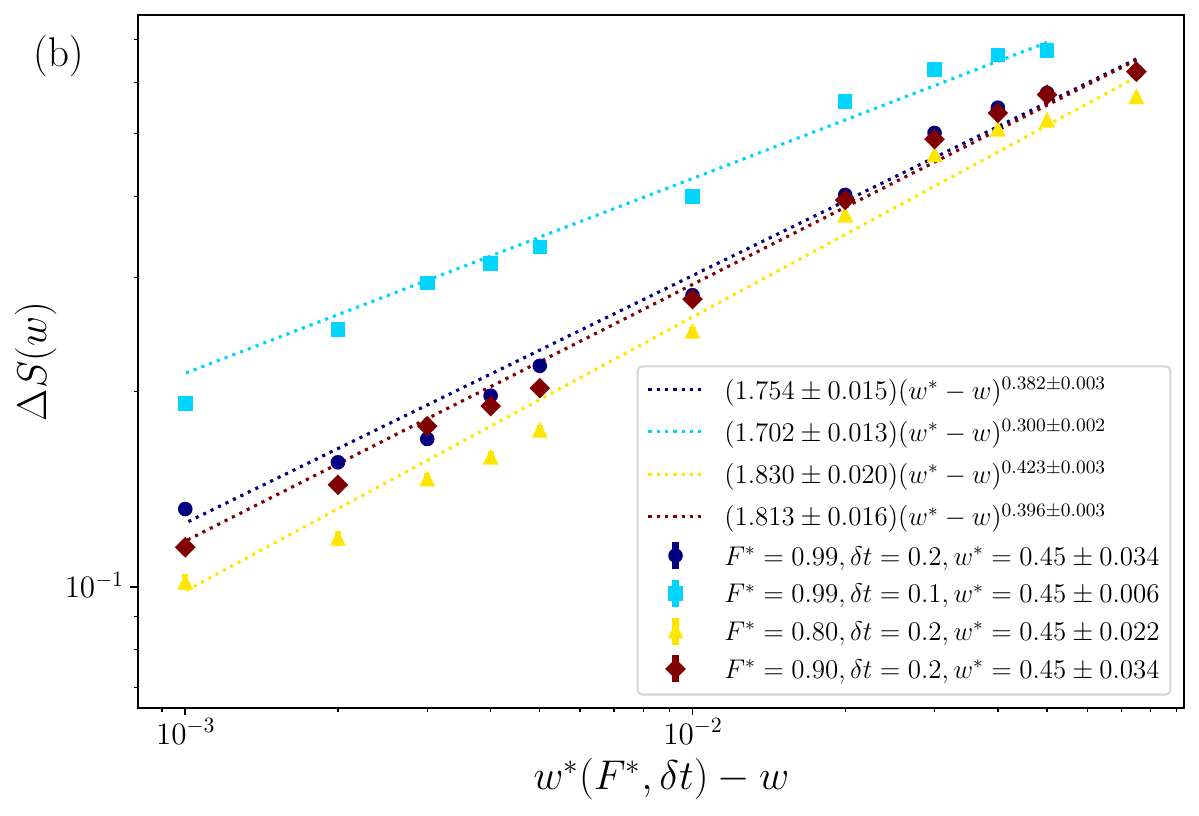}
\caption{Mean entropy $\Sbar(w,F^\ast,\delta t)$ for two qubits using the initial state $|10\rangle$ and the competing targets (M9) with $J=1$ and $p=0.1$.  (a) $\Sbar$ vs $w$ for different $(F^\ast,\delta t)$. 
(b) $\Delta S(w)$ vs  $\wcrit(F^\ast,\delta t)-w$ and several $(F^\ast,\delta t)$ on a double-logarithmic scale; $\alpha$ and $B$ are obtained from fits to Eq.~(M2). }
\label{figS8}
\end{figure}

\section{Entangled initial state}\label{sec8}

As another example for the entanglement transition in the two-qubit case, we consider an entangled initial-state family instead of Eq.~(M8), namely the odd-parity states
\begin{equation}\label{eq:init}
 |\Psi_{\rm odd}(0;a)\rangle= \sqrt{a}\, |01\rangle + \sqrt{1-a}\, |10\rangle.
\end{equation}
These states are entangled for $0<a<1$; we still use the targets (M9). Exchanging both qubits maps $a$ to $1-a$ while leaving both targets and all available operations invariant. 
With a symmetric treatment of ties, the mean entropy thus has the same symmetry. 
For $a=1/2$, the initial state equals the Bell target, but the first cycle is nevertheless carried out before testing the target overlaps. More generally, the initial squared Bell overlap is $1/2+\sqrt{a(1-a)}$. For preparations near $a=1/2$, early stopping can thus affect the observed entropy. 
Figure~\ref{figS7}(a) shows how the sharp entropy change near $\wcrit$, which is clearly visible for small $a$ (and small $1-a$),
weakens as $a$ approaches $a=1/2$. For $0.4\lesssim a\lesssim0.6$, a sharp drop is no longer resolved. This range lies within the interval $|a-1/2|<F^\ast\sqrt{1-(F^\ast)^2}$, where the initial overlap already exceeds $F^\ast$, although the first test follows one cycle. Figure~\ref{figS7}(b) gives fits for selected preparations, illustrating the finite-range fits and the onset behavior of $\Delta S$ for $w<\wcrit(a)$.  This onset can again be fitted by Eq.~(M2).

\section{Fidelity threshold effects} \label{sec9}

Here, we study the effects of varying the fidelity threshold $F^\ast$ and/or the time step $\delta t$ on numerical simulation data, again for $N=2$. In particular, $F^\ast$ appears in the stopping criterion. 
We focus on $F^\ast \ge 0.8$ and $\theta=J\delta t\in \{0.1,0.2\}$, and consider the initial state $|\Psi(0)\rangle=|10\rangle$ with $a=0$ in Eq.~(M8), using the competing targets~(M9).
Instead of varying $a$, we thus vary $F^\ast$ and/or $\theta$, keeping all other resources fixed as in Fig.~M3. 

Figure~\ref{figS8}(a) shows numerical results for $\Sbar(w)$ for several $(F^\ast,\theta)$. 
For the $a=0$ cut, the mean entropy drop remains close to the ridge at $\wcrit(0)\approx 0.45$ 
for all four parameter choices in Fig.~\ref{figS8}(a). 
This value agrees with the ideal click model which predicts $\wcrit(0)=(1-p)/2=0.45$ (for $p=0.1$).  A detailed discussion of the $a=0$ case, taking into account finite-pulse effects 
and effects due to $F^\ast$, is given in Secs.~\ref{sec1}, \ref{sec3} and \ref{sec5}.  Within 
numerical accuracy, the data shown in Fig.~\ref{figS8}(a) is consistent with those results.
Figure~\ref{figS8}(b) reports the corresponding finite-range fits to Eq.~(M2). The exponent $\alpha$ and prefactor $B$ can depend on $(F^\ast,\theta)$. 
Specifically, for $\theta=0.2$, changing $F^\ast$ from $0.99$ to $0.9$ and $0.8$ changes the fitted exponent from $0.382$ to $0.396$ and $0.423$, respectively. For $F^\ast=0.99$ and $\theta=0.1$, the fit gives $0.300$ over the interval shown. We note that for a fixed cycle cutoff, changing the pulse duration also changes the observation time and the expected number of clicks.
In particular, for $N_{\rm cyc}=500$, changing $\theta$ from $0.2$ to $0.1$ reduces the mean number of clicks in the absence of stopping from $37.9$ to $9.87$. 

\begin{figure}
\centering
\includegraphics[width=\linewidth]{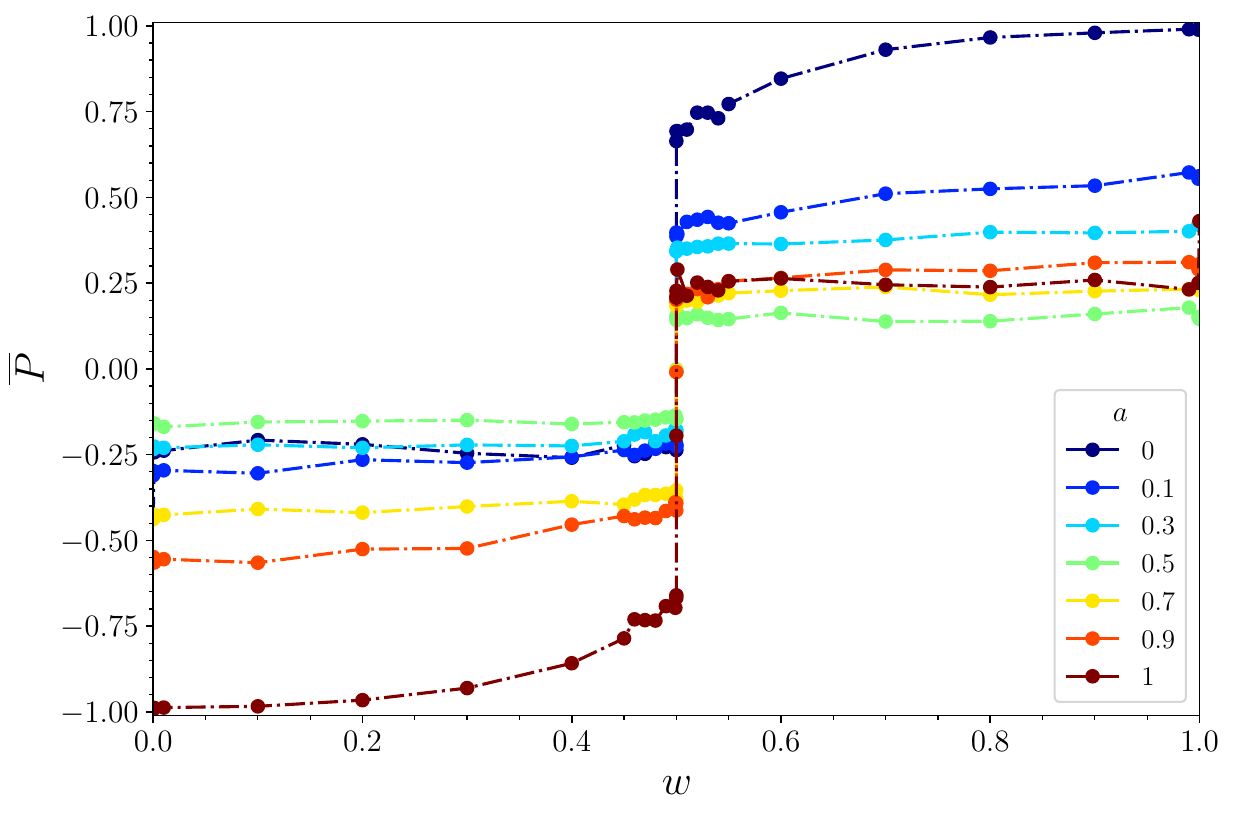}
\caption{
Average parity $\overline{P}$ vs $w$ for several $a$ for the two-qubit protocol 
with the initial states (M8) and the targets \eqref{eq:bell}, where $P=\sigma_1^z\sigma_2^z$. The size of data points is of the order of statistical error bars. Dash-dotted curves are guides to the eye only. }
\label{figS9}
\end{figure}

\section{Parity transition}\label{sec10}

The transition in the trajectory ensemble caused by changing the weight of objectives is
not only manifest in entanglement transitions. Below, we describe a parity transition as example for another type of transition. We again consider a two-qubit system with the initial-state family (M8) but now study Bell target states of opposite parity,
\begin{equation}\label{eq:bell}
 |\Psi_f^{(1)}\rangle=|\Phi_{1,+}\rangle,\qquad |\Psi_f^{(2)}\rangle=|\Phi_{0,-}\rangle.
\end{equation}
Since both targets are maximally entangled, no entanglement transition is expected nor observed. 
Our numerical results for the averaged parity $\overline{P}$ with $P=\sigma_1^z \sigma_2^z$ are shown in Fig.~\ref{figS9}, using the same sampling conventions as above. We now observe a sharp transition in the $w$-dependent parity curves at the $a$-independent weight $w=1/2$. Figure \ref{figS9} also shows a point inversion symmetry between $a$ and $1-a$ at the point $(w,\overline{P})=(1/2,0)$: With symmetric tie handling, we have $\overline P(w,a)=-\overline P(1-w,1-a)$, because $X_1Z_2$ exchanges the two targets, maps $a$ to $1-a$, and reverses the parity.
 
\section{Modified protocol}\label{sec11}

Here, we compare the active steering protocol described throughout this work, where the parameter $w$ controls the weight of competing targets in the cost function, 
with a modified protocol where in each cycle, one chooses a single target in a stochastic manner. In particular, with probability $1-w$, we perform active steering toward target $|\Psi_f^{(1)}\rangle$, while $w$ is the probability for selecting $|\Psi^{(2)}_f\rangle$ in a given time step. 

\begin{figure} 
 \centering
 \includegraphics[width=0.9\linewidth]{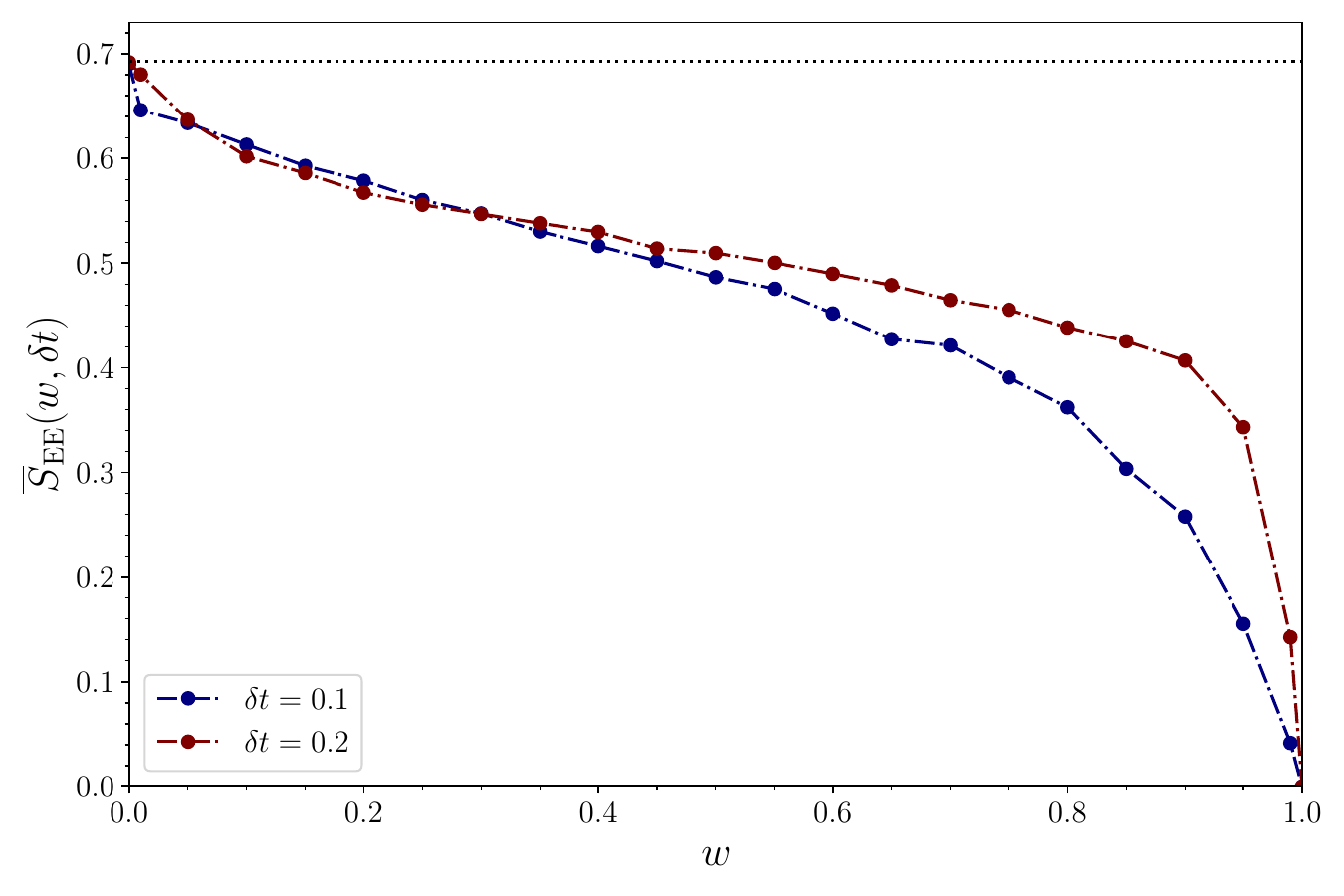}
 \caption{$\Sbar(w,\delta t)$ for two qubits under a modified protocol. For each cycle, we randomly choose only one of the targets in Eq.~(M9) with probability $1-w$ and $w$, respectively, using the initial state (M8) for $a=0$, $J=1$, $F^*=0.99$, $p=0.1$, and different $\delta t$. Dash-dotted curves are guides to the eye only; the dotted horizontal line gives $\ln 2$. }
 \label{figS10}
\end{figure}

Figure~\ref{figS10} shows numerical results obtained under the modified protocol using the initial state (M8) with $a=0$ and the targets (M9). Clearly, the modified decision-making policy does \emph{not}\, drive an entanglement transition. Instead, it causes a smooth crossover between highly and weakly entangled states as $w$ increases. This example shows that the transition discussed in the main text is caused by directly competing objectives in active feedback.
In order to understand why Fig.~\ref{figS10} shows a smooth crossover, we note that at a finite cycle cutoff $N_{\rm cyc}$, we can draw all $N_{\rm cyc}$ independent target labels in advance and ignore them after stopping. A string with $k$ choices of target 2 has probability $w^k(1-w)^{N_{\rm cyc}-k}$. At fixed labels, the conditional mean is independent of $w$, such that the average entropy is \emph{polynomial}\ in $w$, resulting in the crossover behavior seen in Fig.~\ref{figS10}.
With simultaneous objectives, on the other hand, each operation score is affine in $w$ for a fixed history. There are finitely many histories, where between score crossings, the feedback choices, Born probabilities, and the stopping rule are unchanged. The exact finite-$N_{\rm cyc}$ mean entropy is therefore \emph{piecewise constant}\ and can jump at a crossing.

\section{Robustness against choice of predictor}\label{sec12}

Throughout this work, the controller ranks the couplings with the cost-update predictor of Ref.~\cite{Morales2024}, see Eq.~(A3). It resolves the outcomes of measurements, whose probabilities depend on the state and thus reveal information about the system. The two kick signs are equally likely for every state, and the predictor averages over them, as over noise, before evaluating the cost. To test whether the transition depends on this choice, we embed the implemented rule in a one-parameter family that resolves the kick signs to a variable degree. At the end point of the family, every predicted outcome is resolved into a pure state, and we refer to this case as the fully quantum predictor. It treats outcomes without information as if they were measurement records. We use it as an auxiliary benchmark, whose ideal click model can be solved in closed form. We find that the transition persists across the family, except that it reaches the endpoint $w=1$ for the fully quantum predictor at $a=0$. The predictor sets the location of the transition and the ranking of the entropy drops.

\emph{Family of predictors.---}We consider the scores
\begin{equation}
 g_K^{(\lambda)}=\sum_\eta q_\eta\,{\cal C}_w(\rho_\eta(K))-\lambda s_K{\cal D}_K,\quad 0\le\lambda\le1,
 \label{eq:lambda}
\end{equation}
with $q_\eta$, $\rho_\eta(K)$, and $\bar\rho_{\rm click}(K)$ as in Eq.~(A3), $s_K=1$ for a kick ($\phi=i$), and $s_K=0$ for a measurement ($\phi=1$). The quantity
\begin{equation}
 {\cal D}_K=\sum_\eta q_\eta\,{\cal C}_w(\rho_\eta(K))-{\cal C}_w(\bar\rho_{\rm click}(K))
\end{equation}
is the reduction of the predicted cost obtained by averaging the outputs first. It is nonnegative by convexity of the local cost. For $\lambda=1$, Eq.~\eqref{eq:lambda} reduces to Eq.~(A3). For $\lambda=0$, every predicted click outcome is resolved, realizing the fully quantum predictor.

For a kick with system axes corresponding to $A_1$ and $A_2$, the two predicted outputs obey $\rho_-=P_K\rho_+P_K$ with $P_K=A_1A_2$. Their average is
\begin{equation}
 \bar\rho_{\rm click}=\frac{\rho_++\rho_-}{2}=\Pi_+\rho_+\Pi_++\Pi_-\rho_+\Pi_-,
 \label{eq:lens}
\end{equation}
where $\Pi_\pm=(\id\pm P_K)/2$. In the prediction, the unresolved kick sign thus acts as a random Pauli operation $P_K$, which removes the coherence between the eigenspaces of $P_K$. This dephasing lens acts only on the predicted state, in a basis determined by the chosen operation, and never on the trajectory. Since the cost in Eqs.~(M1) and (M6) is linear in the global state and quadratic in the reduced states, Eq.~\eqref{eq:lambda} gives, for a kick, the mean cost of the partially dephased outputs
\begin{equation}
 \widetilde\rho_\eta=\sqrt{1-\lambda}\,\rho_\eta+\left(1-\sqrt{1-\lambda}\right)\bar\rho_{\rm click}.
\end{equation}

\emph{Scores.---}The local Bloch vectors of the two kick outputs are $r_i\hat e_i\pm\delta\mathbf r$ and $s_j\hat e_j\pm\delta\mathbf s$, with $\delta\mathbf r\perp\hat e_i$ and $\delta\mathbf s\perp\hat e_j$. Their means are those of the mean click state in Sec.~\ref{sec1}, and Eq.~\eqref{eq:em-kicklength} fixes the deviations. Equation~\eqref{S6} then generalizes to
\begin{align}
\begin{split}
 8g^{(\lambda)}_{ij}&=8g^{\rm kick}_{ij}+(1-\lambda)(1-p)V_{ij},\\
 V_{ij}&=\sum_{k\ne i}T_{kj}^2+\sum_{l\ne j}T_{il}^2,
\end{split}
 \label{eq:lambda-score}
\end{align}
where $V_{ij}=|\delta\mathbf r|^2+|\delta\mathbf s|^2$ is the variance of the two Bloch vectors over the kick sign. Measurement scores do not depend on $\lambda$.

For a pure two-qubit state, both reduced states have purity $1-C^2/2$, where $C$ here denotes the concurrence. At $\lambda=0$, the local part of the predicted cost is therefore $-(1-p)\langle C^2\rangle/4$, up to terms linear in the mean click state. Here, $\langle C^2\rangle$ is the mean squared concurrence of the post-click states. At $\lambda=1$, the local cost instead credits a kick with $\langle C^2\rangle+V_{ij}/2$, i.e., it reads the spread of the two unresolved outputs as entanglement. For example, at $\ket{10}$, a $(Z,X)$ kick produces one of the product states $\ket1\ket{\pm y}$, where $\sigma^y\ket{\pm y}=\pm\ket{\pm y}$. Both have $C=0$, but $V_{zx}=1$, so that averaging lowers the predicted local cost by $(1-p)/8$. An entangling $(X,X)$ kick has $C=1$ and $V_{xx}=0$, and it receives no such credit.

\emph{Maximal entanglement for $\lambda<1$.---}On a maximally entangled input, $\mathbf r=\mathbf s=0$, the correlations $T_{kl}$ form an orthogonal matrix, and $V_{ij}=2(1-T_{ij}^2)$. By Eq.~\eqref{eq:em-kicklength}, a kick reduces the squared concurrence to $T_{ij}^2$. The measurement with the same axes has the same mean output and preserves maximal entanglement, see Sec.~\ref{sec1}. For $\lambda<1$, Eq.~\eqref{eq:lambda-score} therefore gives the measurement the lower score unless $T_{ij}^2=1$, where the kick acts as a local Pauli operation. Hence, for every $\lambda<1$, maximal entanglement is never lost once reached. At $\lambda=1$, the kick and the measurement tie, and kicks can restore separability, see Eq.~\eqref{eq:em-last-three}. Indeed, the averaged output of a kick with $T_{ij}=0$ has the same maximally mixed reduced states as the input, although both outputs are product states.

\emph{Preparation with $a=0$.---}We here use the ideal click model. At the preparation in Eq.~(M8), $V_{zx}=d^2$ for the $(Z,X)$ kick and $V_{yx}=0$ for the entangling $(Y,X)$ kick, with $d=1-2a$ [Eq.~(A1)]. On the equator at $a=0$,
with the second axis perpendicular to the polarization of qubit 2,
the corresponding values are $1$ and $0$.  Equation~\eqref{eq:lambda-score} thus shifts the crossings $w_1(a)$ and $w_2$ in Eqs.~(A8) and (A7) to
\begin{align}
 \label{eq:shifts}
 \begin{split}
 w_1(a,\lambda)&=\frac{(1-p)d(1-\lambda/2)-p}{1-2p},\\
 w_2(\lambda)&=(1-p)(1-\lambda/2).
 \end{split}
\end{align}
For $a=0$ and $\lambda<1$, the first click produces maximal entanglement below $w_1(0,\lambda)$. If $w_2(\lambda)$ is larger, the second click does so between the two crossings. Above both, qubit~1 stays in $\ket1$. With the permanence of maximal entanglement, the long-time mean entropy for $\lambda>0$ jumps from $\ln2$ to zero at
\begin{equation}
 w_c(\lambda)=\max\{w_1(0,\lambda),w_2(\lambda)\},
\end{equation}
which extends Eq.~(M10) to the whole family. For $0<\lambda<(1-2p)/(1-p)$, which gives $0<\lambda<8/9$ for $p=0.1$, the first-click crossing is the larger one. The jump then forms at the first click and equals $(1-e^{-\mu})\ln2$ at every time $t>0$, where $\mu=2\Gamma t$ is the mean number of clicks. As $\lambda$ decreases from one to zero, $w_c(\lambda)$ increases from $w_2=9/20$ to $w=1$, where the Bell target has zero weight. At fixed weight, the transition can thus be crossed by changing only the predictor. For $w=3/5$, this happens at $\lambda_c=32/45$. For $\lambda=0$, maximal entanglement is reached for every $w<1$, so that the transition at $a=0$ moves to the end point of the interval.  We note in passing that for $\lambda=0$, maximal entanglement remains accessible at $w=1$, where one finds $S_\infty=(4/5)\ln2$.

\emph{Fully quantum predictor for $a>0$.---}At $\lambda=0$, Eq.~\eqref{eq:shifts} gives $w_1(a,0)=1-9a/4$ for $p=0.1$. Below this weight, the first click produces maximal entanglement, which is permanent, so that the long-time mean is $\ln2$. Above it, the first click keeps $Z$ on qubit~1 and produces the entropy $h(a)$ [Eq.~(A4)]. As for $\lambda=1$, see Sec.~\ref{sec1}, it leads to the zero-, positive-, and negative-correlation branches $B_0$, $B_+$, and $B_-$ with probabilities $1/2$, $1/4$, and $1/4$. Until a transverse axis is chosen on qubit~1, the state keeps the form of Eq.~\eqref{S8a}, with orthogonal Pauli eigenstates as conditional states of qubit~2, and its entropy remains $h(a)$. Below, we assume $0<a\le0.1$, $p=0.1$, and $F^\ast=0.99$.

In this family, a transverse axis on qubit~1 can raise the squared concurrence from $u^2$ to one, with $u$ in Eq.~(A1). Equation~\eqref{eq:lambda-score} weighs this gain against the terms linear in the mean click state. For $B_0$ and $B_-$, the two options cross at $2w_0(a)$ [Eq.~(M11)], and for $B_+$, they cross at
\begin{equation}
 w_P(a)=\frac{2dw_0+pu}{d+pu}.
\end{equation}
Compared with the crossings $w_0(a)$ and $w_X(a)$ [Eq.~(A9)] at $\lambda=1$, $w_0$ is doubled, since each pure output of an operation with $Z$ on qubit~1 retains the polarization $d$ on both qubits. Both crossings lie below $w_1(a,0)$, so that they do not affect the mean at $\lambda=0$. Since $w_1(a,0)>1/2$, the parity term in Eq.~\eqref{S6} reverses its role compared with the End Matter: it favors $Z$ for even parity and transverse axes for odd parity. The even-parity states
\begin{equation}
 \ket{E_\varphi}=\sqrt a\ket{00}+e^{i\varphi}\sqrt{1-a}\ket{11}
\end{equation}
keep $Z$ on both qubits above $w_E(a)$ [Eq.~(M12)], which conserves their entropy $h(a)$. For the odd-parity states
\begin{equation}
 \ket{O_\varphi}=\sqrt a\ket{01}+e^{i\varphi}\sqrt{1-a}\ket{10},
\end{equation}
which have $T_{xx}=T_{yy}=u\cos\varphi$, the measurements with two transverse axes produce maximal entanglement. They compete with the measurements with $Z$ on qubit~1 and a transverse axis on qubit~2, and Eq.~\eqref{eq:lambda-score} gives the crossing
\begin{equation}
 w_{\rm odd}(T_{xx})=\frac{(1-p)d^2-p+pT_{xx}}{d-2p+pT_{xx}}.
\end{equation}

For $w>w_1(a,0)$, all minimizing operations at the three branches keep $Z$ on qubit~1. At $B_-$, the kick and the measurement with the axis of qubit~2 along its polarization tie with the parity measurement $(Z,Z)$. At $B_+$, only the measurement with the perpendicular transverse axis on qubit~2 minimizes. At $B_0$, the kick and the measurement with the axis along the polarization, the measurement with the perpendicular transverse axis, and the parity measurement tie. Counting the outcomes of these operations gives
\begin{equation}
\begin{array}{c|c}
 \text{Input}&\text{After one click}\\ \hline
 B_-&(4B_++E+O_u)/6\\
 B_+&B_0\\
 B_0&(4B_0+B_++B_-+E+O_0)/8
\end{array}
\label{eq:lambda0-table}
\end{equation}
where $E$ denotes an even-parity state and $O_T$ an odd-parity state with $T_{xx}=T$. Below $w_{\rm odd}(T)$, a click at $O_T$ produces maximal entanglement. Above $w_{\rm odd}(0)$, $O_0$ is measured with $Z$ on qubit~1 and a transverse axis on qubit~2, which returns it to $B_0$. Let $x_K$ be the probability of eventually reaching maximal entanglement from $K$, with $x_E=0$. Below $w_{\rm odd}(0)$, Eq.~\eqref{eq:lambda0-table} gives $x_{B_0}=x_{B_\pm}=1/2$. Between $w_{\rm odd}(0)$ and $w_{\rm odd}(u)$, it gives $x_{B_0}=x_{B_+}=1/8$ and $x_{B_-}=1/4$. Above $w_{\rm odd}(u)$, no route remains. Starting from the preparation, maximal entanglement is thus reached with probability $(x_{B_+}+x_{B_-}+2x_{B_0})/4$. All other closed classes consist of even-parity states with entropy $h(a)$. Hence, the long-time mean defined in Sec.~\ref{sec2} obeys
\begin{equation}
 \frac{S_\infty(w)-h(a)}{\ln2-h(a)}=\begin{cases}
 1,&w<w_1(a,0),\\
 1/2,&w_1(a,0)<w<w_{\rm odd}(0),\\
 5/32,&w_{\rm odd}(0)<w<w_{\rm odd}(u),\\
 0,&w>w_{\rm odd}(u),
 \end{cases}
 \label{eq:lambda0-profile}
\end{equation}
away from isolated ties, where the left-hand side equals this probability. For $a=0.1$, the three steps lie at $w_1=31/40$, $w_{\rm odd}(0)=119/150$, and $w_{\rm odd}(u)=134/165$. The largest drop occurs at $w_1(a,0)$, and maximal entanglement becomes inaccessible at $w_{\rm odd}(u)<1$. The fully quantum predictor thus retains the two characteristic weights of the transition, a largest drop and a loss of access to maximal entanglement. As $a\to0^+$, all three steps approach $w=1$, in agreement with the case $a=0$. The absence of an interior step at $a=0$ is therefore special to that preparation.

\emph{Intermediate predictors.---}At the three branches and at $\ket{E_\varphi}$ and $\ket{O_\varphi}$, the score of a kick with $Z$ on qubit~1 either coincides with that of the measurement with the same axes or exceeds it by $(1-p)[2(1-\lambda)-(2-\lambda)d^2]/8$. This excess is positive for $0\le\lambda<2u^2/(1+u^2)$. In this range, the crossings $2w_0(a)$, $w_P(a)$, and $w_{\rm odd}(T_{xx})$, as well as Eq.~\eqref{eq:lambda0-table}, do not depend on $\lambda$. Only $w_1(a,\lambda)$ moves, and maximal entanglement becomes inaccessible at $w_{\rm odd}(u)$ throughout. When $w_1(a,\lambda)$ decreases below $w_P(a)$ and $2w_0(a)$, the two-click routes of $B_+$ and of the other two branches reappear. For $a=0.1$ and $\lambda=1/2$, the first operation changes already at $w_1(a,1/2)=11/20$, and up to $2w_0(a)=18/25$, the second click produces maximal entanglement on every trajectory. Setting $x_{B_+}=1$ in Eq.~\eqref{eq:lambda0-table}, the mean then drops from $\ln2$ to $[13\ln2+3h(a)]/16$ at $18/25$, and to $[\ln2+h(a)]/2$ at $w_P(a)=159/215$. The steps at $w_{\rm odd}(0)$ and $w_{\rm odd}(u)$ are unchanged, and the largest drop now occurs at $w_{\rm odd}(0)=119/150$. Changing the predictor thus also changes which crossing carries the largest drop.

\emph{Semiclassical prediction.---}In a literal sense, the implemented predictor is semiclassical. It resolves the outcomes of measurements, whose probabilities depend on the state, and replaces the kick signs, which are equally likely for every state, by classical noise [Eq.~\eqref{eq:lens}]. The controller thus predicts the next cycle as would an observer who discards the kick sign, although the sign is recorded once it occurs. This prediction misjudges the entanglement of individual post-click states. It credits a kick with half the spread $V_{ij}$ of the unresolved outputs, and it registers no loss when a kick turns a maximally entangled state into a product state. Nevertheless, this crude model of the next cycle decides where the transition occurs. For $a=0$, it places the jump in the mean entropy at $w_2=9/20$, whereas the fully quantum predictor defers it to $w=1$, with the same targets, weights, and physical resources. Two qubits thus already realize the situation raised at the end of the main text: a model that cannot predict the entanglement of individual trajectories nevertheless controls the entanglement phase of their ensemble. A controller of a many-body system may benefit from a similarly coarse-grained prediction, which averages over outcomes whose consequences it cannot track. Merging the branches of uninformative outcomes can also keep such predictions tractable when they extend over several cycles. Our results suggest that the choice of this coarse graining acts as an additional control parameter: it shifts the transition and reorders the entropy drops, but the transition itself does not require a fine-tuned predictor.
 
\bibliography{biblio}

%% file: f1.tex
	 \thispagestyle{empty}
	\begin{circuitikz}[scale=0.85]
		\ctikzset{
			capacitors/scale=0.6,
			inductors/coils=5
		}
		
		\begin{scope}[yshift=0cm, xshift=1.cm]
			
			\tikzset{meter/.append style={draw, inner sep=2.5, rectangle, font=\vphantom{A}, minimum width=15, minimum height=10, line width=.8, fill=green!20,
				path picture={
					\draw[black] ([shift={(2pt,4pt)}]path picture bounding box.south west) to[bend left=50] ([shift={(-2pt,4pt)}]path picture bounding box.south east);
					\draw[black,-latex] ([shift={(0,2pt)}]path picture bounding box.south) -- ([shift={(5pt,-1pt)}]path picture bounding box.north);
		}}}
			
			\draw [line width=1pt, fill=orange!60] (1.4,-3.2)
			to (0.7,-3.2)
			to(0.7,-2.5)
			to (1.4,-2.5) -- (1.4,-3.2);
			\node at (1.05,-2.85) {$s_1$};
			
			\draw [line width=1pt, fill=cyan!30] (1.05,-1.5) circle (0.42cm);
			\node at (1.05,-1.5) {$d_1$};
			
			\draw [line width=1pt][dashed] (1.05,-1.95) -- node[left]{$K_1'$} (1.05,-2.45);

			\draw [line width=1pt, fill=orange!60] (2.4,-3.2)
			to (1.7,-3.2)
			to(1.7,-2.5)
			to (2.4,-2.5) -- (2.4,-3.2);
			\node at (2.05,-2.85) {$s_2$};
			
			\draw [line width=1pt, fill=cyan!30] (2.05,-1.5) circle (0.42cm);
			\node at (2.05,-1.5) {$d_2$};
			
			\draw [line width=1pt][dashed] (2.05,-1.95) -- node[left]{$K_2'$} (2.05,-2.45);

			\draw [line width=1pt] (0.65,-1.12) .. controls (1.05,-0.88) and (2.05,-0.88) .. (2.45,-1.12);
			
			\node[meter] at (1.55,-0.65) {};
			
            \draw[->, line width=1pt] (3.3,-2.2) -- (2.6,-2.2);
            \draw[->, line width=1pt] (2.6,-3.4) -- (3.3,-2.9);
			
			\draw [line width=1pt, fill=black!10] (3.35,-3.) -- (7.3,-3.) -- (7.3,-1.7) -- (3.35,-1.7) -- cycle;
			
		\end{scope}
		
		\begin{scope}[yshift=-3cm, xshift=1.cm]
			
			\tikzset{meter/.append style={draw, inner sep=2.5, rectangle, font=\vphantom{A}, minimum width=15, minimum height=10, line width=.8, fill=green!20,
				path picture={
					\draw[black] ([shift={(2pt,4pt)}]path picture bounding box.south west) to[bend left=50] ([shift={(-2pt,4pt)}]path picture bounding box.south east);
					\draw[black,-latex] ([shift={(0,2pt)}]path picture bounding box.south) -- ([shift={(5pt,-1pt)}]path picture bounding box.north);
		}}}
			
			\draw [line width=1pt, fill=orange!60] (1.4,-3.2)
			to (0.7,-3.2)
			to(0.7,-2.5)
			to (1.4,-2.5) -- (1.4,-3.2);
			\node at (1.05,-2.85) {$s_1$};
			
			\draw [line width=1pt, fill=cyan!30] (1.05,-1.5) circle (0.42cm);
			\node at (1.05,-1.5) {$d_1$};
			
			\draw [line width=1pt][dashed] (1.05,-1.95) -- node[left]{$K_1$} (1.05,-2.45);

			\draw [line width=1pt, fill=orange!60] (2.4,-3.2)
			to (1.7,-3.2)
			to(1.7,-2.5)
			to (2.4,-2.5) -- (2.4,-3.2);
			\node at (2.05,-2.85) {$s_2$};
			
			\draw [line width=1pt, fill=cyan!30] (2.05,-1.5) circle (0.42cm);
			\node at (2.05,-1.5) {$d_2$};
			
			\draw [line width=1pt][dashed] (2.05,-1.95) -- node[left]{$K_2$} (2.05,-2.45);

			\draw [line width=1pt] (0.65,-1.12) .. controls (1.05,-0.88) and (2.05,-0.88) .. (2.45,-1.12);
			
			\node[meter] at (1.55,-0.65) {};
			
			\draw[->, line width=1pt] (3.3,-2.2) -- (2.6,-2.2);
            \draw[->, line width=1pt] (2.6,-3.4) -- (3.3,-2.9);
			
			\draw [line width=1pt, fill=black!10] (3.35,-3.) -- (7.3,-3.) -- (7.3,-1.7) -- (3.35,-1.7) -- cycle;

		\end{scope}

		\draw[->, line width=1pt] (0.2,-6.9) -- (0.2,0.3);
		\draw[->, line width=1pt] (0.2,-6.9) -- (4.1,-6.9);
		\node at (-0.7,-5.2) {\large \(t=0\)};
		\node at (-0.7,-2.2) {\large \(t=\delta t\)};
		\node at (1.,-4.5) {\normalsize \(|00\rangle_d\)};
		\node at (1.,-1.5) {\normalsize \(|00\rangle_d\)};
        \node at (2.6,-6.6) {\normalsize \(|\Psi(0;a)\rangle\)};
		\node at (-0.7,-0.2) {\Huge \(\vdots\)};
        \node at (5.7,-0.2) {\Huge \(\vdots\)};
        
		\node at (6.3,-6.4) {\large \( \text{Control Unit}\)};
		\node at (6.3,-5.05) {\footnotesize \( \text{calc.} \langle {\cal C}_w(K_1,K_2;\delta t)\rangle_{\rm ms} \)};
		\node at (6.,-5.4) {\footnotesize \( \rightarrow \text{choose } H\)};
		\node at (6.2,-5.75) {\footnotesize \( \text{for } t=0\)};
  
		\node at (6.3,-3.4) {\large \( \text{Control Unit}\)};
		\node at (6.3,-2.05) {\footnotesize \( \text{calc.} \langle {\cal C}_w(K_1,K_2;2\delta t)\rangle_{\rm ms} \)};
		\node at (6.,-2.4) {\footnotesize \( \rightarrow \text{choose } H\)};
		\node at (6.2,-2.75) {\footnotesize \( \text{for } t=\delta t\)};
	\end{circuitikz}
	